\documentclass[12pt]{article}

\usepackage{scicite}
\usepackage{cite}
\renewcommand{\citeleft}{[}
\renewcommand{\citeright}{]}
\renewcommand{\citepunct}{,}
\usepackage{times}

\usepackage{graphicx}
\usepackage{epsfig}
\usepackage{hyperref}
\hypersetup{
	colorlinks=true,
	linkcolor=blue,
	filecolor=blue,      
	urlcolor=blue,
	citecolor=green,
}
\usepackage{amssymb}
\usepackage{amsmath}
\usepackage{mathrsfs}
\usepackage{color}
\usepackage{rotating} 
\usepackage{longtable,pdflscape,booktabs}
\usepackage{supertabular}
\usepackage{threeparttable}

\usepackage{caption}
\newcommand\figcaption{\def\@captype{figure}\caption}

\newcommand{\ergs}{${\rm erg \ cm^{-2} \ s^{-1}}$ }

\newcommand{\todo}{\ifmmode {\Huge \bullet} \else {\Huge$\bullet$}\fi}

\newcommand{\kms}{\ifmmode {\rm km\,s}^{-1} \else km\,s$^{-1}$ \fi}

\newcommand{\ergcms}{\ifmmode {\rm ergs\,cm}^{-2}\,{\rm s}^{-1} \else ergs\,cm$^{-2}$\,s$^{-1}$\fi}
\newcommand{\ergcmsA}{\ifmmode{\rm ergs}\, {\rm cm}^{-2}\,{\rm s}^{-1}\,{\rm\AA}^{-1} \else ergs\, cm$^{-2}$\, s$^{-1}$\, \AA$^{-1}$\fi}
\newcommand{\ergcmsHz}{\ifmmode{\rm ergs\,cm}^{-2}\,{\rm s}^{-1}\,{\rm Hz}^{-1} \else ergs\,cm$^{-2}$\,s$^{-1}$\,Hz$^{-1}$\fi}
\newcommand{\phcms}{\ifmmode {\rm ph\,cm}^{-2}\,{\rm s}^{-1} \else ,ph\,cm$^{-2}$\,s$^{-1}$\fi}
\newcommand{\phcmsA}{\ifmmode {\rm ph\,cm}^{-2}\,{\rm s}^{-1}\,{\rm\AA}^{-1} \else ph\,cm$^{-2}$\,s$^{-1}$\,\AA$^{-1}$\fi}

\newcommand\Msun{\ifmmode M_{\odot} \else $M_{\odot}$\fi}
\newcommand\msun{\ifmmode M_{\odot} \else $M_{\odot}$\fi}
\newcommand\Lsun{\ifmmode L_{\odot} \else $L_{\odot}$\fi}
\newcommand\Zsun{\ifmmode Z_{\odot} \else $Z_{\odot}$\fi}
\newcommand\mpyr{\ifmmode \Msun\,{\rm yr}^{-1} \else $\Msun\,{\rm yr}^{-1}$ \fi}

\newcommand{\Luv}{\ifmmode L_{1450} \else $L_{1450}$\fi}
\newcommand{\Lop}{\ifmmode L_{5100} \else $L_{5100}$\fi}
\newcommand{\Lthree}{\ifmmode L_{3000} \else $L_{3000}$\fi}
\newcommand{\lledd}{\ifmmode L/L_{\rm Edd} \else $L/L_{\rm Edd}$\fi}
\newcommand{\ledd}{\ifmmode L_{\rm Edd} \else $L_{\rm Edd}$\fi}
\newcommand{\lamLlam}{\ifmmode \lambda L_{\lambda} \else $\lambda L_{\lambda}$\fi}
\newcommand{\lbol} {\ifmmode L_{\rm bol} \else $L_{\rm bol}$\fi}
\newcommand{\llbol}{\ifmmode \log\left(\lbol/\ergs\right) \else $\log\left(\lbol/\ergs\right)$\fi}

\newcommand{\fuv}{\ifmmode f_{\lambda}\left(1450\AA\right) \else $f_{\lambda}\left(1450 {\rm \AA}\right)$\fi}
\newcommand{\fthree}{\ifmmode f_{\lambda}\left(3000\AA\right) \else $f_{\lambda}\left(3000{\rm \AA}\right)$\fi}
\newcommand{\fH}{\ifmmode f_{\lambda}\left(1.65\micron\right) \else
$f_{\lambda}\left(1.65\micron\right)$\fi}

\newcommand{\mbh}{\ifmmode M_{\rm BH} \else $M_{\rm BH}$\fi}
\newcommand{\lmbh}{\ifmmode \log\left(\mbh/\Msun\right) \else $\log\left(\mbh/\Msun\right)$\fi}

\newcommand \Hbeta {\ifmmode {\rm H}\beta \else H$\beta$\fi}
\newcommand \hb    {\ifmmode {\rm H}\beta \else H$\beta$\fi}
\newcommand  \mgii  {\ifmmode {\rm Mg}{\textsc{ii}} \else Mg\,{\sc ii}\fi}
\newcommand  \MGII  {\ifmmode {\rm Mg}\,{\sc ii}\,\lambda2798 \else Mg\,{\sc ii}\,$\lambda2798$\fi}
\newcommand  \siiv  {\ifmmode {\rm Si}\, {\sc iv}\ \else Si\,{\sc iv}\fi}
\newcommand  \SIIV  {\ifmmode {\rm Si}\,{\sc iv}\,\lambda1399 \else Si\,{\sc iv}\,$\lambda1399$\fi}
\newcommand  \civ  {\ifmmode {\rm C}\, {\sc IV}\ \else C\,{\sc IV}\fi}
\newcommand  \CIV  {\ifmmode {\rm C}\,{\sc iv}\,\lambda1549 \else C\,{\sc iv}\,$\lambda1549$\fi}
\newcommand  \NV  {\ifmmode {\rm N}\,{\sc v}\,\lambda1240 \else N\,{\sc v}\,$\lambda1240$\fi}
\newcommand  \nv  {\ifmmode {\rm N}\,{\sc v}\ \else N\,{\sc v}\fi}
\newcommand  \cv  {\ifmmode {\rm C}\,{\sc v}\ \else C\,{\sc v}\fi}
\newcommand  \LyA  {\ifmmode {\rm Ly}\,{\sc $\alpha$}\,\lambda1216 \else Ly\,{\sc $\alpha$}\,$\lambda1216$\fi}
\newcommand  \lya {\ifmmode {\rm Ly}\,{\sc $\alpha$}\ \else Ly\,{\sc $\alpha$}\fi}
\newcommand  \feii {\ifmmode {\rm Fe}\,{\textsc{ii}}\, \else Fe\,{\sc ii}\fi}

\newcommand  \aliii  {\ifmmode {\rm Al}{\textsc{iii}} \else Al\,{\sc iii}\fi}

\newcommand  \CIII  {\ifmmode {\rm C}\,{\sc iii]}\,\lambda1909 \else C\,{\sc iii]}\,$\lambda1909$\fi}
\newcommand  \oi    {\ifmmode \left[{\rm O}\,{\textsc i}\right] \else [O\,{\sc i}]\fi}
\newcommand  \OI    {\ifmmode \left[{\rm O}\,{\textsc i}\right]\,\lambda6300 \else [O\,{\sc i}]$\,\lambda6300$ \fi}

\newcommand  \oii   {\ifmmode \left[{\rm O}\,{\textsc ii}\right] \else [O\,{\sc ii}]\fi}
\newcommand  \OII   {\ifmmode \left[{\rm O}\,{\textsc ii}\right]\,\lambda3727 \else [O\,{\sc ii}]\,$\lambda3727$ \fi}
\newcommand  \oiii  {\ifmmode \left[{\rm O}\,{\textsc iii}\right] \else [O\,{\sc iii}]\fi}
\newcommand  \OIII  {\ifmmode \left[{\rm O}\,{\textsc iii}\right]\,\lambda5007 \else [O\,{\sc iii}]\,$\lambda5007$\fi}

\newcommand{\lmg}{\ifmmode L\left(\mgii\right) \else $L\left(\mgii\right)$\fi}
\newcommand{\fwmg}{\ifmmode {\rm FWHM}\left(\mgii\right) \else FWHM(\mgii)\fi}
\newcommand{\fwciv}{\ifmmode {\rm FWHM}\left(\civ\right) \else FWHM(\civ)\fi}
\newcommand{\fwhm}{\ifmmode {\rm FWHM} \else FWHM\fi}

\def\ergs{\rm erg~s^{-1}}

\def\civ{C {\sc iv}}
\def\feii{Fe {\sc ii}}
\def\mgii{Mg~{\sc ii}}
\def\oiii{[O~{\sc iii}]}

\title{Deceleration of a fast quasar outflow on kiloparsec scales} 

\author{
Yaqi Chen$^{a,b}$,
Zhicheng He$^{a,b,*}$,
Guilin Liu$^{a,b,*}$,
Weihao Bian$^{c,*}$, \\
Guobin Mou$^{c}$,
Enci Wang$^{a,b}$,
Yu Rong$^{a,b}$,
Yongquan Xue$^{a,b}$,\\
Tinggui Wang$^{a,b}$,
Luis C. Ho$^{d}$,
and Hui Guo$^{a,b}$
\\[1.5ex]
\parbox{0.95\textwidth}{
\centering
\normalsize
$^{a}$Department of Astronomy, University of Science and Technology of China, Hefei 230026, China\\[0.5ex]
$^{b}$School of Astronomy and Space Science, University of Science and Technology of China, Hefei 230026, China\\[0.5ex]
$^{c}$Department of Physics and Institute of Theoretical Physics, Nanjing Normal University, Nanjing 210023, China\\[0.5ex]
$^{d}$Kavli Institute for Astronomy and Astrophysics, Peking University, Beijing 100871, China
}
\\[1.5ex]
\normalsize{$^{*}$Corresponding authors.}\\
\normalsize{E-mail addresses: zcho@ustc.edu.cn (Z. He),}\\
\normalsize{glliu@ustc.edu.cn (G. Liu), whbian@njnu.edu.cn (W. Bian).}
}

\date{}

\begin{document} 


\baselineskip16pt

\maketitle 




\label{sec1}

Energetic outflows from quasars are thought to shape galaxy evolution, yet the location where they efficiently couple to the host-galaxy interstellar medium (ISM) remains poorly constrained. We report a reddened luminous quasar hosting a multi-component broad absorption line (BAL) outflow. By determining the locations of individual BAL components, we construct a velocity–radius relation spanning from hundreds of parsecs to kiloparsec scales. The outflow velocity \textbf{reaches $15,000$ -- $20,000~\kms$} within a few hundred parsecs, but declines to $\sim10,000  \kms$ and $\sim3,000~\kms$ for BAL components inferred to lie beyond $\sim1$ kpc. This velocity–radius relation places the deceleration zone of the quasar outflow at kiloparsec scales, providing circumstantial evidence that quasar winds efficiently couple to the host-galaxy ISM on galactic scales. 


Active galactic nuclei (AGN) or luminous quasar with outflowing gas frequently show BALs in their spectra, providing a key diagnostic of the presence and properties of the outflows. BAL outflows have long been regarded as one of the primary mechanisms of AGN feedback \cite{fabian2012,he2022}, playing a pivotal role in shaping the evolution of their host galaxies by interacting with the interstellar medium (ISM).
This coupling may affect the recycling and kinematics of the gas, and may even contribute to the expulsion of gas from the galaxy\cite{zubovas2012}.
For quasar-driven outflows to influence galaxy evolution, they must dynamically interact with the ISM or inflowing gas, which can modify their kinematic properties, leading to reduced acceleration or even deceleration. 
Therefore, studying the kinematics of quasar outflows, and in particular the evidence for braking at galactic scales, provides essential and direct insight into the processes through which quasar outflows may couple with the host-galaxy ISM.

Despite their importance, BAL outflows present significant observational challenges. Their broad absorption features with typical absorption width exceeding 2000 \kms , obscure critical spectral details, making traditional density-sensitive diagnostic techniques based on excitation states inapplicable. This limitation has left the kinematic properties and deceleration processes of BAL outflows largely unexplored. 
Addressing these gaps requires innovative observational methods and theoretical approaches to probe the physical and dynamical properties of these enigmatic outflows, shedding light on their role in shaping galaxy evolution.

\label{sec2}
\textbf{BAL troughs} usually exhibit variations over timescales ranging from several days to years \cite{capellupo2011,grier2016,hemler2019,2020ApJS..247...40X,2024MNRAS.528.6496H} and variations in more than 80\% of BALs are dominated by the variations in radiation from accretion disks \cite{he2017}. 
Determining the distances of BAL outflows is crucial for understanding their physical origins and their potential role in AGN feedback. 
Based on this, we propose a series of methods to measure the distances of BAL gas \cite{he2019, he2022}. 
Here we report on a luminous BAL quasar  (\textbf{see Fig. S2 (online) }for its spectrum), \textbf{Sloan Digital Sky Survey (SDSS)} J142404.67+532949.3 (J1424; $z = 2.763$), with a bolometric luminosity of $L_{\mathrm{bol}} = 10^{46.9}\,\mathrm{erg\,s^{-1}}$.
This object exhibits multiple velocity-component BAL troughs and has been observed 71 times between 2013 and 2018 as part of the Sloan Digital Sky Survey Reverberation Mapping (SDSS-RM) project\cite{shen2024}, revealing \civ\ BAL variability\cite{hemler2019}. 

\begin{figure*}
\centering
\includegraphics[width=0.95\textwidth]{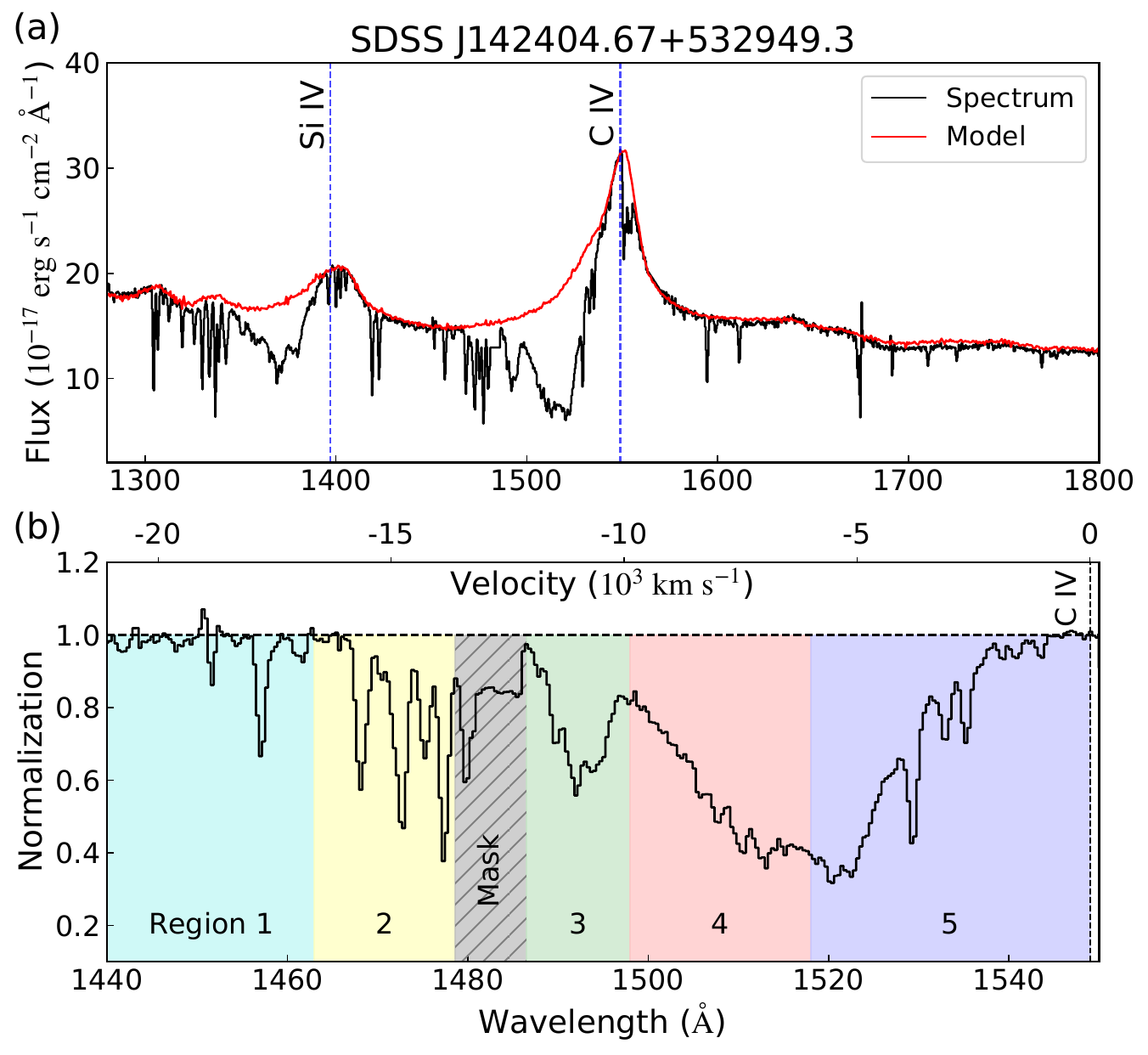}
\caption{\textbf{C IV broad absorption line in SDSS J142404.67+532949.3.}
\textbf{(a)} The C IV blue-side broad absorption structure is shown based on the composite spectrum generated by taking the geometric mean of all 71 spectroscopic observations. \textbf{(b)} For a preliminary kinematic analysis of the BAL outflow, we divide the BAL profile into five outflow components based on visual inspection. Regions with unreliable flux are excluded from the analysis. 
} \label{fig1}
\end{figure*}

As shown in Fig.~\ref{fig1}, to obtain the kinematic information of the outflow, we visually divided the BAL into five velocity intervals, based on the detailed profile of the absorption trough. Our analysis reveals a significant negative correlation between the equivalent width of BAL troughs and the luminosity of \textbf{1500 \AA\ }reconstructed from the continuum and emission-line fitting, indicating that its BAL variations are dominated by variations in accretion disk radiation (see \textbf{Fig. S3 (online)} and \textbf{Fig. S4 (online)}). 
Through a detailed analysis of the BAL variations of multiple components of this source, we obtained its kinematic information and found a radial velocity structure in which lower outflow velocities are observed at larger galactocentric distances on kiloparsec scales. 

We first briefly introduce the basic principles of our method for measuring BAL outflow distance $R$. The ionization state of a gaseous outflow responds to changes in the ionizing continuum over the recombination timescale, $t_{\rm r}$ \cite{krolik1995}. This relationship connects the gas ionization state to the ionizing continuum intensity over $t_{\rm r}$.  
To illustrate this method, consider a BAL quasar observed at three epochs satisfying the following criteria (\textbf{see Methods for details (online)}):  

\begin{enumerate}
    \item The time interval between epochs 1 and 2 ($\Delta T_{12}$) is shorter than that between epochs 1 and 3 ($\Delta T_{13}$), i.e., $\Delta T_{12} < \Delta T_{13}$.  
    \item The continuum flux variation amplitude at 1500 \AA\ between epochs 1 and 2 ($|(\Delta L/L)_{12}|$) is greater than that between epochs 1 and 3 ($|(\Delta L/L)_{13}|$).  
\end{enumerate}

If $t_{\rm rec} < \Delta T_{12}$, we expect the BAL variability amplitude between epochs~1 and~2 to be larger than that between epochs~1 and~3. We classify such cases as ``G1''. Conversely, if $t_{\rm rec} > \Delta T_{12}$, the BAL variability between epochs~1 and~2 will be smaller, while the amplitude between epochs~1 and~3 will be greater; these cases are classified as ``G2''. As $t_{\rm r}$ increases, the probability that the variability amplitude between epochs~1 and~2 exceeds that between epochs~1 and~3 decreases. The detailed certification procedures for G1 and G2 are described in \textbf{Section S3 and S4} of the Supplementary Information. 

We define $N_{\rm G1}$ and $N_{\rm G2}$ as the number counts of certified G1 and G2 cases, respectively. The G1 fraction, $F_{\rm G1}$, is then given by
\[
F_{\rm G1} = \frac{N_{\rm G1}}{N_{\rm G1} + N_{\rm G2}}.
\]
It is evident that $F_{\rm G1}$ decreases with increasing $t_{\rm r}$ (see panel~a of \textbf{Fig. S1 (online)}). In this work, we use the $F_{\rm G1}$ curve (\textbf{see Methods for details (online)}) to constrain $t_{\rm r}$ and subsequently derive the outflow distance $R$.

\begin{figure*}
\centering
\includegraphics[width=0.8\textwidth]{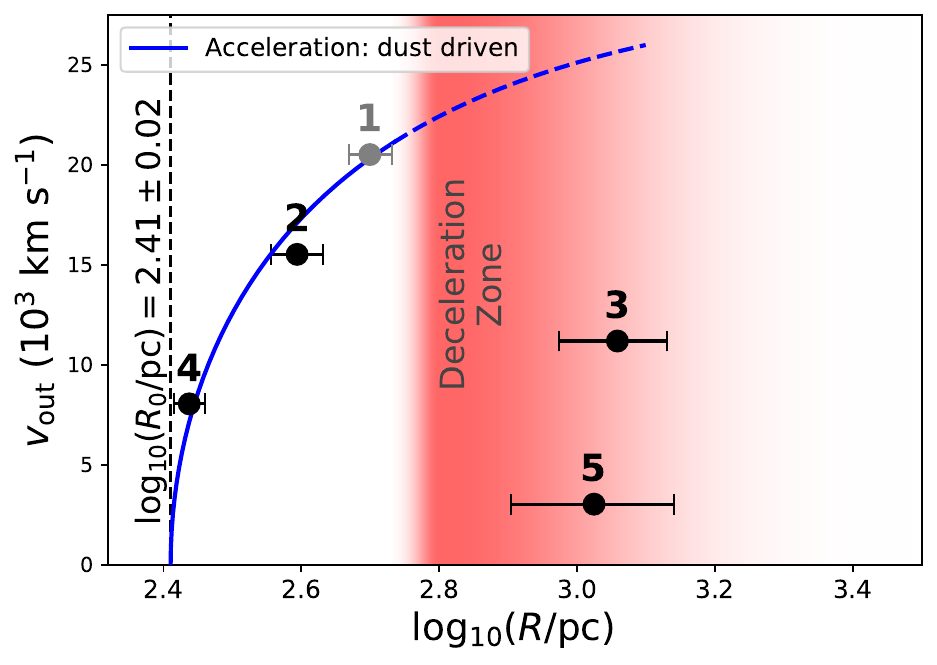}
\caption{\textbf{Radial velocity structure of the BAL outflow on J1424.}
The inferred distances of outflow components 1–5 are 
$\log_{10} [R/\rm pc]$=\(10^{2.70_{-0.03}^{+0.03}}\), \(10^{2.59_{-0.04}^{+0.04}}\), \(10^{3.06_{-0.09}^{+0.07}}\), \(10^{2.44_{-0.02}^{+0.02}}\), \(10^{3.03_{-0.12}^{+0.11}}\), respectively. 
Horizontal error bars denote the 1$\sigma$ uncertainties.
The outflow velocity increases from \textbf{$\sim$8,000 to $\sim$20,500 \kms} over distances of a few hundred parsecs, while lower-velocity outflowing components are detected at radii of $\sim$1~kpc.
The blue curve represents the acceleration phase fitted with a dust-driven model. The vertical dashed line marks the best-fit launching radius $\log_{10} (R_0/\rm pc) = 2.41 \pm 0.02$. 
The red shaded region indicates the possible deceleration region of the outflow. 
The gray symbol for \textbf{component} 1 indicates that this component is more susceptible to potential contamination from intervening absorption systems because it lies at the edge of the BAL trough, and its inferred distance should therefore be interpreted with caution. 
} \label{fig3}
\end{figure*}

As shown in panel a of \textbf{Fig. S2 (online)}, we apply this method to J1424 and obtained the $F_{\rm G1}$ values and corresponding recombination timescales for the outflow gas in five BAL velocity components. The $F_{\rm G1}$ are 50.3$\pm $1.2\% (844/1679), 50.8$\pm $1.6\% (496/976), 41.2$\pm $1.2\% (715/1735), 55.0$\pm $0.9\% (1564/2846), and 42.9$\pm $1.3\% (616/1435) for the five velocity components (from components 1 to 5), respectively, with the case counts obtained by applying the variability verification to all possible triple-epoch combinations of the 71 spectroscopic observations. And the corresponding recombination timescales are $10^{1.27\pm0.05}$, $10^{1.25\pm0.06}$, $10^{2.16\pm0.15}$, $10^{1.11\pm0.03}$, $10^{1.93\pm0.18}$ days, respectively. As shown in panel b of \textbf{Fig. S1 (online)}, we can roughly see a trend that as the recombination timescales increase, the outflow velocity first increases and then decreases. 
Furthermore, we measured the column densities of Si IV and C IV absorption troughs and combined them with the photoionization model to obtain the ionization parameter $\log_{10} U$ and hydrogen column density $\log_{10} N_{\rm H}$ of each component. 
The ($\log_{10} U$, $\log_{10} [N_{\rm H}/\rm cm^{-2}]$) values for components 1 to 5 are 
$(-2.53^{+0.03}_{-0.06},\, 18.42^{+0.05}_{-0.04})$, 
$(-2.37^{+0.06}_{-0.03},\, 18.90^{+0.01}_{-0.01})$, 
$(-2.40^{+0.03}_{-0.00},\, 18.81^{+0.01}_{-0.02})$, 
$(-2.20^{+0.03}_{-0.05},\, 19.35^{+0.01}_{-0.01})$, and 
$(-2.50^{+0.16}_{-0.14},\, 19.61^{+0.07}_{-0.03})$, respectively. 
By combining recombination timescales and $\log_{10} U$, we can obtain the distance of each outflow component. The distances of components 1 to 5 are: \(10^{2.70_{-0.03}^{+0.03}}\), \(10^{2.59_{-0.04}^{+0.04}}\), \(10^{3.06_{-0.09}^{+0.07}}\), \(10^{2.44_{-0.02}^{+0.02}}\), \(10^{3.03_{-0.12}^{+0.11}}\) parsecs,
respectively. 
It should be noted that the highest-velocity component (\textbf{component} 1) lies at the edge of the BAL trough, where the absorption is relatively shallow and therefore more susceptible to potential contamination from intervening absorption systems than the other components. Although this component exhibits a corresponding Si IV absorption feature (see \textbf{Fig. S10 (online)}) and shows variability correlated with the continuum, the possibility of contamination cannot be completely excluded. Accordingly, we display its result in gray in \textbf{Fig.~\ref{fig3}} to indicate that it should be interpreted with caution. 
Here, it is evident that a fundamental phenomenon is that adjacent components in velocity space have vastly different distances from the center of the galaxy.
As shown in \textbf{Fig.~\ref{fig3}}, the radial velocity structure of the outflow is clearly revealed. The outflow velocity increases from \textbf{$\sim$8,000 \kms\ at a galactocentric distance of $\sim$273 pc to $\sim$20,500 \kms\ at $\sim$500 pc.} In contrast, outflowing components detected at larger distances of $\sim$1,000 – 1,100pc exhibit substantially lower velocities of only $\sim$10,000~\kms\ and $\sim$3,000~\kms. 
This phenomenon suggests a radially decelerating velocity profile on kiloparsec scales. 


%

\label{sec3}

The core result of this work is the radial velocity structure of fast outflows on kiloparsec scales, which may indicate interactions between the outflow and the host-galaxy gas. Here we discuss possible acceleration mechanisms of the outflow.

Conventional models for subrelativistic outflows often invoke winds originating from the accretion disk of the central black hole \cite{murray1995}, suggesting an acceleration phase taking place at scales substantially smaller than a parsec. Models with a larger launching radius exist as well, and a dusty outflow driven by radiation pressure has long been discussed \cite{konigl1994,he2022,ishibashi2024}. 
Dust is an intrinsic component of quasar outflows, as demonstrated by the combination of SDSS and Wide-field Infrared Survey Explorer (WISE) datasets \cite{2014ApJ...786...42Z}. The median spectral energy distribution (SED) of BAL quasars is systematically redder than that of non-BAL quasars \cite{2013MNRAS.432.1525B}. This reddening is consistent with extinction by Small Magellanic Cloud (SMC)-like dust \cite{2003ApJ...594..279G,2016arXiv161103733G}, with visual extinctions ($A_V$) ranging from 0.06 to 0.15 magnitudes. In J1424, it is evident that the acceleration range far exceeds the scale of the accretion disk. Coincidentally, we find that the BAL gas in J1424 exhibits a similar V-band optical depth of $\tau_{\rm V} \sim 0.1$ to that of typical BAL quasars. However, its hydrogen column density is significantly lower, with $N_{\rm H} \sim 10^{19}~\mathrm{cm^{-2}}$, compared to the commonly observed $N_{\rm H} > 10^{22}~\mathrm{cm^{-2}}$ in BAL systems \cite{hamann2019}. This leads to a high dust-to-gas ratio of $\tau_{\rm V} / N_{\rm H} \sim  10^{-20}~\mathrm{cm^2}$, in contrast to the typical BAL value of $\sim 10^{-23}~\mathrm{cm^2}$. Notably, the dust-to-gas ratio in J1424 is about an order of magnitude higher than that of the Milky Way. So we attempted to fit the observed results using a \textbf{dust-driven} model.

In a dust-driven outflow, the relationship between the distance $R$ from the galactic center and the outflow velocity $v$ can be expressed as \cite{he2022}:

\begin{align}
v = \sqrt{1-\frac{R_0}{R}} v_{\text{max}}, 
\label{eq:dust-driven}
\end{align}
where the maximum outflow velocity is given by \( v_{\text{max}} = \sqrt{\frac{L_{\text{UV}}(1 - e^{-\tau_{\text{UV}}})}{2\pi R_0 m_p N_{\rm H} c}} \); \( m_p = 1.67 \times 10^{-27} \, \text{kg} \) is the mass of a proton; \( N_{\rm H} \) is the column density of the outflowing gas; \( c \) is the speed of light; 
the term \( R_0 \) represents the initial launching radius of the outflow, while \( \tau_{\text{UV}} \) denotes the optical depth in the ultraviolet (UV) band.

For a typical quasar SED, the combined luminosity from the optical, UV, and extreme UV (EUV) bands accounts for approximately two-thirds of the bolometric luminosity, leading to an estimate of \( L_{\text{UV}} \approx (2/3) L_{\text{bol}} \). In our case, with \( L_{\text{bol}} = 10^{46.89} \) erg s\(^{-1}\), the corresponding UV luminosity is approximately \( L_{\text{UV}} = 10^{46.71} \) erg s\(^{-1}\). 
To estimate the optical depth in the UV, we applied the extinction curve of SMC to the non BAL composite spectrum to fit the spectrum of J1424, and obtained an extinction depth of 0.13 for J1424 in the V-band \( A_V = 0.13 \),
results in \( \tau_{\text{UV}} \sim 1.3 \).

As shown in Fig.~\ref{fig3}, model fitting results in a best-fit launching radius $\log_{10} R_0/{\rm pc}=2.41\pm 0.02$.
As a result, the outflow in this source accelerates from 0 to $10^4~\kms$ over a distance ranging from 100~pc to 500~pc, which is far larger than the launching radius of the disk wind. For comparison, considering a typical quasar with a central black hole mass of $10^9$ solar masses, its Schwarzschild radius $R_s$ is approximately $10^{-4}$~pc. The typical acceleration region of accretion disk winds spans from $100\,R_s$ to $1000\,R_s$, corresponding to a range of roughly 0.01~pc to 0.1~pc. 
This implies that the acceleration region of the fast dusty outflow in this source is about 10,000 times larger than that of a typical accretion disk wind. 
To our knowledge, few outflows with terminal velocities exceeding $\sim10^4~\mathrm{km~s^{-1}}$ have been observed on such large spatial scales.
The best-fit optical depth in the UV band is \( \tau_{\text{UV}} =0.60 \pm 0.12\), which did not exceed the estimated $\tau_{\text{UV}}$ mentioned above. This indicates that the dust content in this source is sufficient to drive the formation of fast gas outflow at a scale of 100 pc. 

Another method for analyzing the acceleration/deceleration mechanism of outflow is to search for the shift phenomenon of absorption lines. For accretion disk winds, the outflow velocity accelerates from 0 to 10,000 \kms\ over a spatial scale of \textbf{0.01-- 0.1 pc}, corresponding to an annual velocity shift of approximately 1,000 \kms\ in the absorption troughs—an amount that is readily detectable given current spectral resolutions. In contrast, for large-scale dust-driven winds, the annual velocity shift is only about \textbf{1--10 \kms}, making it challenging to detect within a few years using existing spectroscopic capabilities. In practice, detections of significant velocity drifts are extremely rare \cite{grier2016}, supporting the interpretation that most BAL outflows originate from spatial scales much larger than those of the accretion disks.


J1424 is located at a redshift of $z\sim2.7$, where intervening absorption systems may contaminate the observed BAL profiles. To examine this possibility, we converted both the C,IV and Si,IV absorption profiles into velocity space using the red component of each doublet as the reference wavelength, as shown in \textbf{Fig. S10 (online)}. Most absorption components exhibit corresponding structures over similar velocity intervals in both the C,IV and Si,IV profiles, supporting a common physical origin. Small offsets in several narrow absorption features may arise from multiple unresolved sub-outflows with different relative C,IV and Si,IV absorption strengths, which can slightly shift the observed local trough minima or line centroids. By contrast, intervening absorbers are typically isolated and randomly distributed doublets, making such systematic correspondence less likely.


Furthermore, we detect correlations between the equivalent widths of several absorption troughs and the continuum flux level, indicating that these absorption systems are intrinsic to the quasar rather than unrelated foreground absorbers. 
In our variability analysis, we require the variability significance in each identified variable interval to exceed the 3$\sigma$ level, whereas intervening absorbers are generally static and unlikely to exhibit such variability.
Their primary effect would therefore be limited to the measurements of ionic column densities and ionization parameters.

We note that two Si IV doublet features at the highest-velocity end and around the zero-velocity boundary lack corresponding C IV absorption components and are therefore likely associated with intervening absorbers. These features are excluded from the subsequent ionic column-density fitting 
. 
In addition, some sharp spikes embedded within the broad absorption profiles cannot be conclusively ruled out as foreground contamination. We therefore acknowledge that intervening absorption may contribute at some level, although its overall impact is likely limited because such features are largely blended within the intrinsic broad absorption troughs.


In summary, our analysis reveals a radial velocity structure in a quasar-driven outflow in which the accelerating outflow at  about 100 pc is consistent with a dust-driven model, while lower-velocity outflowing components are detected at larger distances on kiloparsec scales. This indicates that the deceleration region of fast outflows in this source is approximately at the kpc scale.
The inferred physical conditions suggest that this behavior may be associated with interactions between the outflow and the surrounding interstellar medium. 

\section*{Competing Interests}
The authors declare that they have no competing interests.

\section*{Acknowledgments}

Z. C. He is supported by the National Natural Science Foundation of China (Grant Nos. 12633004, 12192220, 12192221) and the National SKA Program of China (No. 2025SKA0130100). 
G. -L. L. acknowledges the research grants from the China Manned Space Project (No. CMS-CSST-2021-A06 and No. CMS-CSST-2021-A07), the National Natural Science Foundation of China (No. 11421303), and the Fundamental Research Funds for the Central Universities.
G.-B. M was supported by the National Natural Science Foundation of China (No. 11703022), and the Fundamental Research Funds for the Central Universities (No. 2042019kf0040).
W. B was supported by the National Natural Science Foundation of China (No. 11973029).
L.-C. H was supported by the National Science Foundation of China (11721303, 11991052) and the National Key R\&D Program of China (2016YFA0400702).

\section*{Author contributions}
Zhicheng He presented the idea, made partial calculations and wrote the manuscript. Yaqi Chen made the calculations and wrote the initial draft. Guilin Liu revised the main text. Weihao Bian, Guobin Mou, Tinggui Wang and Luis C. Ho comments on the model. Hui Guo made significant contributions to the Monte Carlo simulations. All authors discussed and gave comments on the contents of the paper.

\section*{Appendix A. Supplementary material}

Supplementary materials to this article can be found online.

\bibliographystyle{scibull_custom}
\bibliography{ref}

\clearpage

\end{document}


\maketitle
\clearpage

\noindent \textbf{\huge Information}

This PDF file includes:\\
Supplementary Materials and Methods\\
Supplementary Figure 1 to 13\\
Supplementary Table 1 to 6\\

\clearpage


\section*{Materials and methods}

\section{Basic description of SDSS J142404.67+532949.3}

Broad absorption lines (BALs) are complex absorption systems composed of multiple components. To investigate their origin and acceleration mechanisms, He et al.\cite{he2022} divided \civ\ BALs into three velocity regimes: low (0–5000~\kms), medium (5000–10,000~\kms), and high velocity ($>$10,000~\kms). They further required that all three components exhibit variability simultaneously. Applying these criteria to the Sloan Digital Sky Survey (SDSS) DR16 quasar catalog (DR16Q)\cite{2020ApJS..250....8L}, they identified a sample of 46 quasars.

Among these, we highlight a particularly remarkable source: SDSS J142404.67+532949.3 (hereafter J1424) at redshift $z = 2.763$, which has been spectroscopically observed 71 times (see Fig. 1 for its spectral example). This object exhibits two key features: (1) the variability of its five BAL subcomponents is strongly \textbf{negatively} correlated with the continuum luminosity at 1500~\AA, indicating that photoionization dominates the observed changes; and (2) the velocity evolution of these components follows a clear pattern---initial acceleration followed by deceleration. This makes J1424 an exceptional case for studying the deceleration of high-velocity outflows, which is an evidence of the interaction between outflow and ISM.

\section{Spectral fitting for SDSS J142404.67+532949.3}
\label{L1500-EW}

To obtain normalized BAL troughs, we modeled the non-absorbed regions of each quasar spectrum using a library of 165 composite quasar templates \cite{wang2015} free of absorption features, constructed from the Sloan Digital Sky Survey Data Release 10 (SDSS DR10). These templates were scaled by a double power-law continuum, defined as: 
\begin{align}
    S_\lambda = A[1] \left( \frac{\lambda}{2000 \, \text{Å}} \right)^{A[2]} + A[3] \left( \frac{\lambda}{2000 \, \text{Å}} \right)^{A[4]}.
\end{align}

To accurately model potential emission line variations, a Gaussian component was included at relevant emission-line wavelengths. Due to increased noise and absorption complexity at extreme wavelengths, the fitting was restricted to the rest-frame wavelength range $1260 - 2750\,\text{Å}$. Initially, we scaled all templates using only the double power-law function and selected the ten best-fitting templates based on the fraction of data points within the $1\sigma$ uncertainty range. These ten templates were then refitted with the inclusion of the Gaussian emission-line component. The best-fitting template was automatically selected based on the fraction of spectral pixels whose residuals are smaller than the corresponding $1\sigma$ flux uncertainties, although manual checks and adjustments of initial parameters were performed if necessary to ensure optimal fitting. 

Using the fitted non-absorption profiles, we calculated the EW of the C IV BAL troughs as follows:

\begin{align}
    \text{EW} = \int_{\lambda_1}^{\lambda_2} \left(1 - \frac{F(\lambda)}{F_c(\lambda)}\right) \, d\lambda,
\end{align}
where \(F(\lambda)\) is the observed flux and \(F_c(\lambda)\) is the fitted non-absorption profile flux. The luminosity at $1500 \, \text{\AA}$ was defined as the average flux from the three pixels nearest to this wavelength to reduce the influence of noise in individual pixels.

In order to study the kinematics of the BAL, we divided the BAL profile into five velocity components based on visual inspection (Fig.1
). The rest-frame wavelength intervals for the five components are as follows: \(1430 \sim 1463\,\text{\AA}\), \(1463 \sim 1478.6\,\text{\AA}\), \(1486.5 \sim 1498\,\text{\AA}\), \(1498 \sim 1518\,\text{\AA}\), and \(1518 \sim 1549\,\text{\AA}\), respectively. 

Spearman rank correlation coefficients were calculated to quantify the relationship between the equivalent width (EW) and the continuum luminosity at 1500\,\AA, where the latter was measured from the reconstructed unabsorbed continuum obtained through continuum and emission-line fitting, both globally and within individual velocity component. Our analysis confirmed a significant correlation across all five velocity components of the BAL outflow in SDSS J142404.67+532949.3, supporting the hypothesis that the variability in the BAL troughs is primarily driven by changes in the incident ionizing continuum (Fig.~\ref{fig_ex2}).

Dust is an intrinsic component of quasar outflows, as demonstrated by the combination of SDSS and Wide-field Infrared Survey Explorer (WISE) datasets. The median SED of BAL quasars is systematically redder than that of non-BAL quasars \cite{2009ApJ...692..758G,2011MNRAS.410..860A,2013MNRAS.432.1525B}. This reddening is consistent with extinction by Small Magellanic Cloud (SMC)-like dust, with visual extinctions (\(A_V\)) typically ranging from 0.06 to 0.15 magnitudes.

To estimate the dust extinction in J1424, we fitted its composite spectrum using a non-absorbing quasar template reddened by the SMC extinction curve \cite{2003ApJ...594..279G}, yielding an extinction value of \(A_V \approx 0.13\) (Fig.~\ref{fig_ex1}).

\section{Recombination time-scale inference from photoionization-driven absorption line variability}
\label{G1/G2}
The ionization state of a gaseous outflow responds to variations in the ionizing continuum over a characteristic recombination timescale, \( t_{\rm rec} \) \cite{barlow1992,krolik1995}. This response acts as a smoothing process, such that the ionization state reflects the time-averaged ionizing continuum over the preceding \( t_{\rm rec} \). For instance, the equivalent width of the \civ\ absorption line traces the mean ionizing flux incident on the gas over the timescale \( t_{\rm rec} \).
Consequently, when the time interval between two observations \( \Delta T \) is shorter than \( t_{\rm rec} \), the variability amplitude of the smoothed ionizing continuum becomes smaller. As a result, the change in the ionization state of the absorbing gas—and hence the variation in the \civ\ absorption line—is expected to be weak.

To infer the recombination timescale \( t_{\rm rec} \) from a statistical point of view for a specific quasar, we adopt a similar methodology \textbf{proposed in \cite{he2022}}. We consider a BAL quasar observed at three distinct epochs, selected based on the following criteria:

\begin{enumerate}
    \item The time interval between epochs 1 and 2 (\( \Delta T_{12} \)) is shorter than that between epochs 1 and 3 (\( \Delta T_{13} \)), i.e., \( \Delta T_{12} < \Delta T_{13} \).
    \item The variation in continuum flux at 1500\,\AA\ between epochs 1 and 2 (\( |(\Delta L/L)_{12}| \)) is greater than that between epochs 1 and 3 (\( |(\Delta L/L)_{13}| \)).
\end{enumerate}

Under these conditions and the assumption of the UV continuum at 1500A closely linked to the real ionizing flux for C IV, if \( t_{\rm rec} < \Delta T_{12} \), the BAL variation should more closely track the instantaneous continuum change between epochs 1 and 2, resulting in a larger amplitude than that observed between epochs 1 and 3. We classify such cases as “G1”. Conversely, if \( t_{\rm rec} > \Delta T_{12} \), the response of the BAL to the continuum variation between epochs 1 and 2 is smoothed out, and the variation between epochs 1 and 3 becomes more prominent; we label these as “G2”. As \( t_{\rm rec} \) increases, the probability of observing G1-like behavior decreases.

\begin{figure*}
\centering
\includegraphics[width=0.95\textwidth]{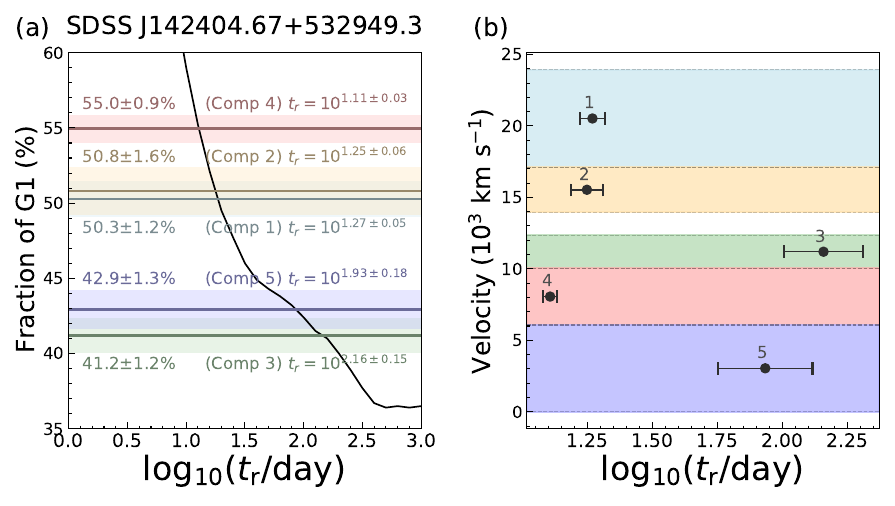}
\caption{\textbf{The recombination time scales of different velocity components of outflow gas in SDSS J142404.67+532949.3.}
(\textbf{a}) The black curve is the simulated G1 fraction curve that varies with the recombination time scales. The width of each horizontal line represents the uncertainty in the probability measurement. From high to low velocity, the G1 fractions are 50.3$\pm $1.2\% (844/1679), 50.8$\pm $1.6\% (496/976), 41.2$\pm $1.2\% (715/1735), 55.0$\pm $0.9\% (1564/2846), and 42.9$\pm $1.3\% (616/1435). (\textbf{b}) The corresponding recombination timescales obtained from panel (a) are plotted against velocity. The derived recombination times are $10^{1.27\pm0.05}$, $10^{1.25\pm0.06}$, $10^{2.16\pm0.15}$, $10^{1.11\pm0.03}$, $10^{1.93\pm0.18}$ days, respectively.
Notably, in components 3 and 5, the G1 fractions fall below 50\%, leading to inferred $t_r$ values that are nearly an order of magnitude larger, corresponding to physical scales on the order of kiloparsecs.
}\label{fig2}
\end{figure*}

\begin{figure*}
\centering
\includegraphics[width=0.9\textwidth]{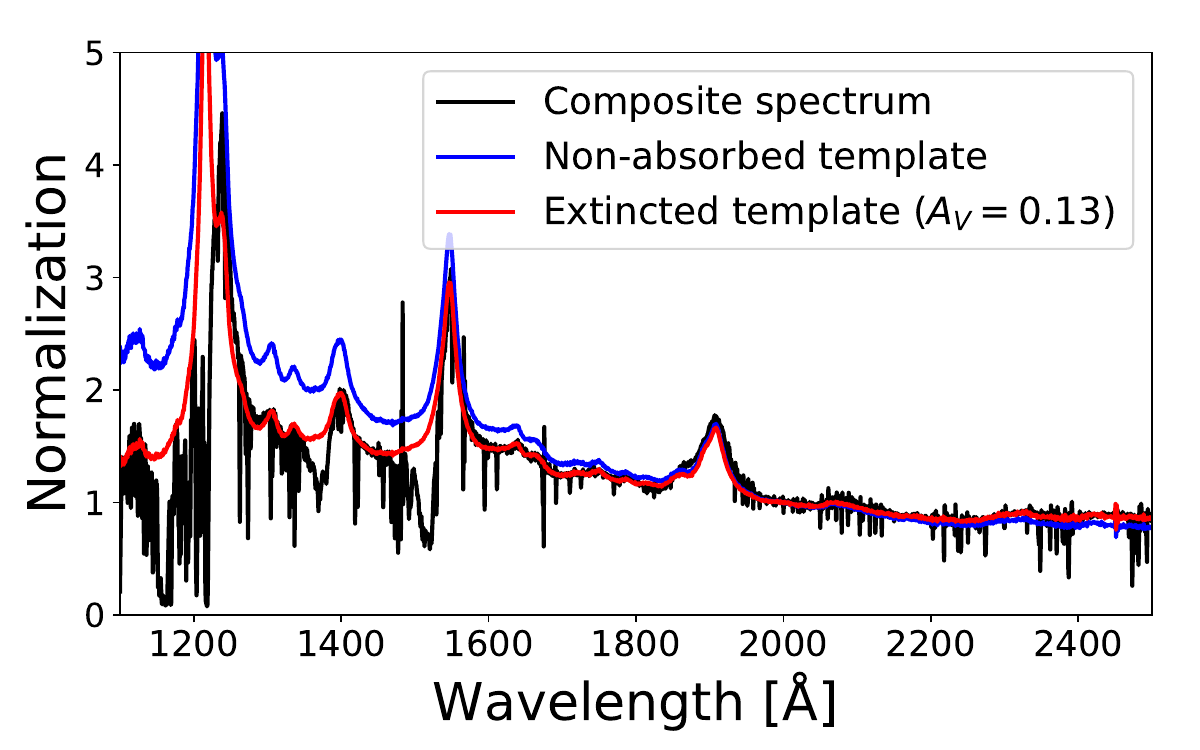}
\caption{\textbf{The spectrum of J1424.}
The black curve shows the composite spectrum of J1424. We model the continuum using a non-absorbed quasar template modulated by a double power law, with additional Gaussian components included at the locations of emission lines. We applied the Small Magellanic Cloud (SMC) extinction curve to the non absorbing template and obtained the extinction value of  J1424.}\label{fig_ex1}
\end{figure*}

We define \( N_{\rm G1} \) and \( N_{\rm G2} \) as the number of confirmed G1 and G2 cases, respectively. The G1 fraction is then defined as:
\[
F_{\rm G1} = \frac{N_{\rm G1}}{N_{\rm G1} + N_{\rm G2}}.
\]
Clearly, \( F_{\rm G1} \) decreases with increasing \( t_{\rm rec} \) (see panel a of Fig.~\ref{fig2}
). In this work, we use the observed \( F_{\rm G1} \) curve to constrain \( t_{\rm rec} \), and subsequently derive the outflow distance \( R \).

\section{The fraction of G1 obtained from multiple spectral observations}
\label{G1}
To measure $F_{\rm G1}$, we examined all ternary combinations of J1424 spectra. We restricted our analysis to spectra pairs with the variability at \textbf{1500 \AA}, defined as relative luminosity changes \(|\Delta L/L| = |2(L_2 - L_1)/(L_1 + L_2)|\) greater than 0.05 and a difference exceeding 20\% between the short and long intervals in order to ensure sufficiently strong continuum variability \cite{he2019,he2022}—i.e.,
\(|\Delta L/L|_{\text{long}} > 0.05\), \(|\Delta L/L|_{\text{short}} > 0.05\), and \(|\Delta L/L|_{\text{short}} - |\Delta L/L|_{\text{long}} > 20\%\).

As shown in Fig.~\ref{fig_ex3}, to identify variability intervals in the \civ\ trough, we scaled the higher signal-to-noise ratio spectrum in each pair using a double power-law fit, with an additional Gaussian component to account for emission-line variability, matching it to the lower S/N spectrum.

We then sequentially examined pixels in the \civ\ trough to identify intervals of continuous unidirectional flux variations. An interval was confirmed if it contained at least one pixel showing variability above $2\sigma$ and at least one neighboring pixel above $1\sigma$. We merged intervals separated by fewer than 4 pixels and discarded intervals with a cumulative significance $N_{\sigma}<3$, where
$N_{\sigma} = \frac{ \sum \left|\Delta\text{flux}\right|}{\sqrt{\sum \sigma^2}}$.
For each velocity component, variability events were classified as G1 if the shorter-interval pair ($\Delta T_{\text{short}}$) exhibited $N_{\sigma}>3$ and was greater than the longer-interval pair ($\Delta T_{\text{long}}$), and classified as G2 if the longer-interval pair exhibited $N_{\sigma}>3$ and was greater than the shorter-interval pair. 
Among all ternary spectral combinations exhibiting significant variability, the resulting probabilities $F_{\rm G1}$ for each velocity \textbf{component} (from 1 to 5) were:
$50.3\pm1.2\%$(844/1679), $50.8\pm1.6\%$(496/976), $41.2\pm1.2\%$(715/1735), $55.0\pm0.9\%$(1564/2846), $42.9\pm1.3\%$(616/1435).
The detailed information on the BAL variaitons and G1 fractions for each velocity component is provided in the Supplementary Tables \textbf{2 -- 6}.
In the next section, we will simulate the curve of the fraction of G1 changing with the recombination timescale. By combining the simulated G1 curve with the observed G1 values, we will obtain recombination timescales for each outflow component.

\section{Simulate the curve of G1 fraction varying with recombination timescales}
\label{FG1-tr-Simulation}
In this section, we simulate the G1 fraction by inserting the observed time intervals and continuum variability amplitudes into mock 1500\,\AA\ light curves generated using the Damped Random Walk (DRW) model \cite{2010ApJ...708..927K}, as implemented in the \texttt{astroML} Python package \cite{2009ApJ...698..895K}.

First, we determine the parameters used to generate the DRW light curves. Typical luminous quasars (\(M_{\text{BH}} = 10^9 M_\odot\), $M_i = -25$) at 1500 Å have a DRW characteristic timescale $\tau = 150 \, \text{days}$, with an amplitude parameter $\mathrm{SF}_\infty=0.3$ \cite{2017ApJ...847..132G} \cite{2010ApJ...721.1014M}. This adopted black hole mass is also consistent with the reverberation-mapping measurement of J1424, which yields $log M_{\rm BH}/M_{\odot} = 9.10 \pm 0.01$ \cite{2019ApJ...887...38G}.
The ionization photon energies from C III to C IV and from C IV to C V are approximately 47.9 eV ($259 \, \text{\AA}$) and 64.5 eV ($192 \, \text{\AA}$), respectively.
Based on empirical wavelength dependencies, where the characteristic timescale scales as $\tau \propto \lambda^{2/3}$ in the UV/optical regime \cite{2017ApJ...847..132G} and as $\tau \propto \lambda^2$ if related to the thermal timescale \cite{2010ApJ...721.1014M}, we estimated the characteristic timescale at ionizing wavelengths ($\sim200\,\text{\AA}$). 
Given that quasars at $1500 \, \text{\AA}$ have a characteristic timescale of $\tau = 150 \, \text{days}$ \cite{2010ApJ...721.1014M,2017ApJ...847..132G}, extrapolating via the UV/optical relation yields $\tau \approx 40 \, \text{days}$ at $200 \, \text{\AA}$, while the thermal scaling suggests $\tau \approx 2.7 \, \text{days}$. These estimates indicate that $\tau$ at ionizing wavelengths could span from a few days to several tens of days. To balance these estimates and avoid extreme values that could bias the simulation results, we adopted an intermediate value of $\tau = 10 \, \text{days}$ in our simulations.

In each simulation run, we first compile a list of all spectroscopic pair combinations that were retained following the variability verification, each defined by their short and long time intervals ($\Delta T_{\text{short}}$, $\Delta T_{\text{long}}$) and corresponding relative flux variations ($|\Delta L/L|{\text{short}}$, $|\Delta L/L|{\text{long}}$). The simulation proceeds as follows:

(1) For each combination of two spectroscopic pairs formed from a triplet of spectra in the list, we search for a DRW light curve where three flux points can be found such that their temporal spacing exactly matches the input $\Delta T_{\text{short}}$ and $\Delta T_{\text{long}}$, and their relative flux differences agree with the input $|\Delta L/L|_{\text{short}}$ and $|\Delta L/L|_{\text{long}}$ within a 6\% tolerance.

(2) Once a suitable DRW light curve and the corresponding points are identified, we simulate G1/G2 classifications across various response timescales $t_r$ ($\log_{10} t_r$ ranging from –0.5 to 3 in steps of 0.1) (see Fig.~\ref{fig_ex4} for an illustrative example). At each trial value of $t_r$, we take the mean flux over the $t_r$-long interval preceding each relevant point in the DRW light curve, and then calculate $|\Delta L/L|_{\text{mean,short}}$ and $|\Delta L/L|_{\text{mean,long}}$ accordingly. If $|\Delta L/L|_{\text{mean,short}} > |\Delta L/L|_{\text{mean,long}}$, the event is classified as G1; otherwise, it is G2.

(3) Repeating steps (1) and (2) for all spectroscopic pairs in the list yields the G1 fraction for each $t_r$, resulting in a $F_{\rm G1}$–$t_r$ relation curve.

(4) Repeating the above procedure thousands of times ensures statistical convergence, providing a robust and stable $F_{\rm G1}$–$t_r$ curve. The final $F_{\rm G1}$–$t_r$ curve used in our analysis is the statistically stable result obtained by averaging 5000 repeated simulations.

As shown in Fig.~\ref{fig2}
, by substituting the measured $F_{\rm G1}$ values (Section~\ref{G1/G2}) into this simulation-derived curve, we derive the recombination timescales $t_r$ for each velocity component to be $10^{1.27\pm0.05}$, $10^{1.25\pm0.06}$, $10^{2.16\pm0.15}$, $10^{1.11\pm0.03}$, and $10^{1.93\pm0.18}$ days, respectively.

\section{Calculate the distance from the outflow component to the central supermassive black hole-accretion disk}
\label{v-Profile}
In the previous section, we have derived $t_r$ for each component based on variations in BAL.
Here, we further describe how to use $t_r$ to calculate the outflow distance.
\textbf{Firstly, we can obtain the electron density from the recombination-timescale equation, whose applicability in the high-ionization limit has also been discussed and demonstrated by \cite{He2025}:}

\begin{align}
t_r = \left[-f\alpha_{\mathrm{CIV}}n_e\left(\frac{n_{\mathrm{CV}}}{n_{\mathrm{CIV}}} - \frac{\alpha_{\mathrm{CIII}}}{\alpha_{\mathrm{CIV}}}\right)\right]^{-1}.
\label{eq:4}
\end{align}
Here the typical value of the variation amplitude in the incident ionizing flux, $f$, is about 0.1 \cite{he2022}. The recombination coefficients for C IV (from C V to C IV), $\alpha_{\mathrm{CIV}} = 5.3 \times 10^{-12}$, and for C III (from C IV to C III), $\alpha_{\mathrm{CIII}} = 2.1 \times 10^{-11}$, were obtained from the Chianti atomic database version 8.0 \cite{CHIANTI} at a canonical temperature of $2 \times 10^{4}$ K. 
The ionic concentration ratio $\frac{n_{\mathrm{CV}}}{n_{\mathrm{CIV}}}$ can be obtained from the Cloudy (v23.01) photoionization simulation \cite{Cloudy2023}.

Given that C IV is a prevalent high-ionization species in quasar outflows, we assume a fully ionized plasma with solar abundances, for which $n_e \approx 1.2\,n_{\rm H}$ and therefore $n_{\rm H} \approx 0.83\,n_e$ \cite{2006agna.book.....O}.
We then calculate the outflow radius $R$ from the definition of the ionization parameter:
\[
U = \frac{Q_{\rm H}}{4 \pi R^2 n_{\rm H} c},
\]
where $Q_{\rm H}$ is the emission rate of hydrogen-ionizing photons (with energies above 13.6 eV) from the central active galactic nucleus (AGN). This quantity is derived as the average from three AGN spectral energy distributions (SEDs): UV-soft \cite{UV-soft-SED}, MF87 \cite{MF87}, and HE0238 \cite{HE0238}. $c$ denotes the speed of light. 
The ionization parameter $U$ itself is constrained in Section~\ref{cloudy-simulation} by comparing the ionic column densities of C IV and Si IV predicted by Cloudy simulations with those measured from observed spectra.

In this manner, we determine the distance of \textbf{each outflow component} with different velocities. As shown in Fig.~2
, the resulting distances for components 1 through 5 are \(10^{2.70_{-0.03}^{+0.03}}\), \(10^{2.59_{-0.04}^{+0.04}}\), \(10^{3.06_{-0.09}^{+0.07}}\), \(10^{2.44_{-0.02}^{+0.02}}\), \(10^{3.03_{-0.12}^{+0.11}}\) parsecs, respectively. These measurements allow us to construct the velocity–radius profile of the outflow, which clearly exhibits a phase of acceleration followed by a sudden deceleration at larger radii.

\section{Fitting of BAL troughs}
To measure ionic column densities, we normalized the composite J1424 spectrum by the best-fit non-absorption profile. 
We employed a partial-covering absorption model to fit the resonance doublet lines of Si IV (1393.8, 1402.8 \AA) and C IV (1548.2, 1550.8 \AA), assuming a constant covering factor across each absorption trough. 
The optical depth ratio of each doublet was fixed at the theoretical value (approximately 2, given their oscillator strength ratios).

\begin{align}
    I(\nu) = 1 - C + C e^{-\tau(\nu)},
\end{align}
where \(C\) is the covering factor and \(\tau(\nu)\) is the optical depth of the ions at velocity \(\nu\).


Prior to fitting, we rebinned the spectrum to intervals of 0.5 Å using linear interpolation. The fitting was conducted using a nonlinear least squares approach (scipy.optimize.curve\_fit \cite{2020NatMe..17..261V}), constraining the lower optical depth limit to $\tau = -0.1$ to account for flux normalization uncertainty and noise contamination (Fig.~\ref{fig_ex5}).

The set of equations below expresses the normalized flux in each velocity bin under the partial-covering model. Because C IV and Si IV are doublets, absorption from the two components overlaps within the blended velocity range, resulting in multiplicative terms containing two absorption components in the intermediate equations. The corresponding expressions are given below:
\begin{align*}
I_{v_1} &= 1 - C + C e^{-\tau(v_1)} \\
&\vdots \\
I_{v_k} &= 1 - C + C e^{-\tau(v_k)} \\
I_{v_{k+1}} &= \left[ 1 - C + C e^{-\tau(v_{k+1})} \right] \left[ 1 - C + C e^{-2\tau(v_1)} \right] \\
&\vdots \\
I_{v_{n-k}} &= \left[ 1 - C + C e^{-\tau(v_{n-k})} \right] \left[ 1 - C + C e^{-2\tau(v_{n-2k})} \right] \\
I_{v_{n-k+1}} &= 1 - C + C e^{-2\tau(v_{n-2k+1})} \\
&\vdots \\
I_{v_n} &= 1 - C + C e^{-2\tau(v_{n-k})}.
\end{align*}

Here, \(\tau\) is the optical depth of the red line in the doublet, so the optical depth of the blue line is \(2\tau\). There are a total of \(n\) equations and \(n-k+1\) unknown variables, where \(k=5\) represents the $0.5 \, \text{\AA}$ wavelength interval. 


Using the best-fit optical depth profile, we determined the ionic column density via:
\begin{align}
    N_{\text{ion}} = \frac{3.7679 \times 10^{14} \, \text{cm}^{-2}}{\lambda f} \int \tau(\nu) \, d\nu.
\end{align}

Here, \(\lambda\) and \(f\) are the wavelength and oscillator strength of the transition, respectively, and the velocity \(\nu\) is in units of km s\(^{-1}\). 

The C IV column densities for components 1 to 5 are measured to be $\log_{10} N_{\mathrm{C\,IV}} = 14.51 \pm 0.04$, $15.15 \pm 0.05$, $15.04 \pm 0.01$, $15.68 \pm 0.03$, $15.68 \pm 0.24$,
respectively.
The corresponding Si IV column densities are measured to be $\log_{10} N_{\mathrm{Si\,IV}} = 13.79 \pm 0.05$, $14.28 \pm 0.02$, $14.20 \pm 0.03$,
$14.70 \pm 0.01$, $14.99 \pm 0.01$, respectively.

\section{Cloudy simulation for $N_H$ and ionization parameter \( U \)}
\label{cloudy-simulation}

We performed photoionization modeling using Cloudy (v23.01)\cite{Cloudy2023} to determine the hydrogen column density $N_H$ and ionization parameter U as well as the number density ratio $\frac{n_{\mathrm{CV}}}{n_{\mathrm{CIV}}}$ of the outflowing gas. 

Since the ionization state of the gas is weakly dependent on electron density at a given U, we adopted a typical value of $n_e = 10^5 \text{cm}^{-3}$. Based on previous AGN outflow studies, we assumed a metal abundance of $Z = 2 Z_{\odot}$ for all outflow components \cite{HE0238,2007ApJ...658..829A,2012ApJ...758...69B,2013ApJ...762...49B}. We performed simulations using three different AGN spectral energy distributions (SEDs): UV-soft \cite{UV-soft-SED}, MF87 \cite{MF87}, and HE 0238 \cite{HE0238}, taking the mean of their outputs.

Simulations were conducted over a 2D grid: Ionization parameter: $\log_{10} U = -3.5$ to $\log_{10} U = 3$ (step size: 0.1 dex); Hydrogen column density: $\log_{10} N_H = 16$ to $\log_{10} N_H = 22$ (step size: 0.1 dex).
At each grid point, we simulated the corresponding C IV and Si IV column densities, compared them against the observed values, and ultimately derived the U and $N_H$ parameters that best fit the observational data.

The comparison between the Cloudy simulation results and the observational data is shown in Fig.~\ref{fig_ex6}. The blue and orange lines represent the values of $N_H$ that can reproduce the observed column densities of C IV and Si IV, respectively, at each ionization parameter $U$. The shaded regions of the same color indicate the corresponding $1\sigma$ observational uncertainties. The red cross in each panel denotes the adopted values and their associated uncertainties, which are derived through a Monte Carlo (MC) process.
Specifically, we construct Gaussian distributions based on the measured column densities and $1\sigma$ errors of C IV and Si IV from the spectra. In each iteration, a random value is drawn independently from each distribution as a mock observation. These are then compared to the Cloudy-predicted ion column densities over the $U$–$N_H$ grid. Using interpolation, we derive the corresponding $U$–$N_H$ curves for each ion, and identify their intersection point as the best-fitting solution for that iteration. This procedure is repeated 10,000 times, resulting in a distribution of intersection points shown as green dots in each panel. The median (50th percentile) of this distribution is adopted as the final value, and the 16th to 84th percentiles define the uncertainty range.
The final results are summarized in Table \ref{tab:bal_params}.


After obtaining the best-fit ionization parameter $U$ and hydrogen column density $N_{\mathrm{H}}$, we used these values together with the other input parameters in Cloudy to simulate the number density ratio $\frac{n_{\mathrm{CV}}}{n_{\mathrm{CIV}}}$. Since the simulation results vary with depth, we adopted the average value over the entire depth range as the final result, and used the range of variation as the uncertainty. 
\textbf{The resulting number density ratios for components 1 to 5 are $0.036^{+0.004}_{-0.004}$, $0.172^{+0.007}_{-0.002}$, $0.172^{+0.006}_{-0.002}$, $0.261^{+0.025}_{-0.007}$, $0.084^{+0.015}_{-0.006}$, respectively.} 

\section{Effect of the choice of characteristic timescale $\tau_{\mathrm{DRW}}$ in DRW-simulated light curves}
To assess the impact of the chosen characteristic timescale $\tau_{\mathrm{DRW}}$ in the DRW model on the mapping between the simulated G1 event probability and the recombination timescale $t_r$, we tested three different values of $\tau_{\mathrm{DRW}}$. In addition to the baseline parameter of $\tau_{\mathrm{DRW}} = 10$ days, we also constructed the mappings using $\tau_{\mathrm{DRW}} = 3$ days and $30$ days. The results are shown in Fig.~\ref{fig_ex7}.

The comparison indicates that the choice of $\tau_{\mathrm{DRW}}$ indeed affects the outcome. When the recombination timescale $t_r$ is small, a higher $\tau_{\mathrm{DRW}}$ leads to a larger value of $t_r$ corresponding to the same G1 event probability. Conversely, at larger $t_r$, the trend reverses.

Taking \textbf{component} 4 for a G1 event probability of 55\% as an example, where the dependence on $\tau_{\mathrm{DRW}}$ appears to be strongest, the corresponding values of $t_r$ are $10^{0.83}$ days and $10^{1.35}$ days for $\tau_{\mathrm{DRW}} = 3$ and $30$ days, respectively. In other words, a one-order-of-magnitude increase in $\tau_{\mathrm{DRW}}$ results in approximately a threefold increase in $t_r$ (0.52 dex). Since the outflow distance scales as $R \propto t_r^{1/2}$, the inferred distance only increases by a factor of $\sim 1.82$ (0.26 dex).

Moreover, regardless of the choice of $\tau_{\mathrm{DRW}}$, the resulting mapping between G1 event probability and recombination timescale $t_r$ remains monotonically decreasing.
Therefore, the variation in $\tau_{\mathrm{DRW}}$ does not affect our overall conclusions.

\section{Robustness of the G1 fraction against the EW detection threshold}
\label{sec:Robustness_G1}
We perform additional simulations, presented in Fig.~\ref{fig_ex10}, \ref{fig_ex11}, \ref{fig_ex12}. A 1000-day DRW continuum light curve is generated, and 50 observational epochs are randomly selected. The optical-depth profile of the absorbing gas is assumed to be Gaussian in velocity space, with a characteristic optical depth of unity and a velocity dispersion of 1000 km\,s$^{-1}$; the gas is in the high-ionization, negative-response regime, with an optical-depth response slope of $-1$. For a recombination timescale of 30 days, Fig.~\ref{fig_ex10} compares the resulting optical-depth and EW variations. The ionic response is governed by the ionizing flux averaged over the recombination timescale rather than by its instantaneous value, demonstrating that weak EW variability can arise from a finite recombination timescale even when the optical depth is not large. Fig.~\ref{fig_ex11} shows the correlation between the EW and the instantaneous continuum flux for recombination timescales of 10, 30, and 100 days: the Spearman coefficient weakens systematically with increasing timescale, from $-0.72$ at 10\,d to $-0.46$ at 30\,d and $-0.34$ at 100\,d. A strong EW--continuum correlation therefore requires not only that photoionization drives the absorption variability, but also that the recombination timescale is sufficiently short for the ionic population to respond to continuum changes.

Fig.~\ref{fig_ex12} examines the sensitivity of the inferred G1 fraction to the EW detection threshold. In detecting absorption-line variability, the detected variability covers a trough width of at least 5\,\AA, with a typical depth variation of 0.1 across the trough; this corresponds to a characteristic detectable EW variation of approximately 0.5\,\AA. Varying the detection threshold from $T=0$ to $T=0.5$\,\AA\ changes the G1 fraction only very weakly: at $\tau_{\rm rec}=10$, 30, and 100\,d, the fraction shifts from 0.625 to 0.633, from 0.508 to 0.507, and from 0.442 to 0.434, respectively, \textbf{i.e.,} by less than 0.01 in all cases. Meanwhile, at least $\sim$84\% of the examples (96\%, 94\%, and 84\% for the three timescales, respectively) still satisfy $\max(\Delta{\rm EW}_S,\Delta{\rm EW}_L)\ge T=0.5$\,\AA\ and remain in the sample. Significant fluctuations emerge only when the detection threshold is high and the recombination timescale is long---conditions under which the fraction of events with detectable variability becomes very small (\textbf{e.g.,} \ at $T=2$\,\AA\ and $\tau_{\rm rec}=100$\,d, only $\sim$3\% of the examples retain detectable variability)---far outside the adopted detection regime.

It is also worth emphasizing that events with little or no detectable EW variability are not automatically discarded in our method: an event is excluded only when both $\Delta{\rm EW}_{\rm abs}$ and $\Delta{\rm EW}_{\rm cont}$ fall below their respective detection thresholds. The exclusion criterion therefore does not simply remove all absorption troughs with weak EW variability.

Taken together, these tests demonstrate that the inferred G1 fraction is robust against plausible EW detection thresholds under the adopted simulation assumptions. Although some changes in ionic column density may remain undetected in the EW, this effect does not substantially alter the G1 fraction over the parameter ranges explored. 

\section{Whether non-variable observations should be included in calculating the G1 fraction}
The key point of our method is that the G1 fraction is defined using BAL variability detections, rather than all observations regardless of whether BAL variability is detected. Specifically, Group 1 consists of observations with shorter spectroscopic time intervals and larger continuum variability amplitudes, whereas Group 2 consists of observations with longer time intervals and smaller continuum variability amplitudes. We define G1 as cases in which the detected BAL variability is more significant in Group 1 than in Group 2. Thus, the G1 fraction is calculated among the cases showing detectable BAL variability, with non-variable cases falling outside the G1/G2 classification.

This definition is essential to the physical basis of our method. For a shorter recombination timescale, the BAL responds more rapidly to continuum variations, making the relative occurrence of G1 cases higher. The recombination timescale is therefore inferred from the relative frequencies of the two detected BAL variability types, G1 and G2. Including cases without detected BAL variability in this classification would change the quantity being measured and would not follow the definition of our method.

In section~\ref{sec:Robustness_G1}, , we examined the G1 fraction using different BAL variability detection thresholds. We found that the G1 fraction changes very little across these thresholds. However, we emphasize that threshold independence is not a requirement of our method. Rather, this empirical stability is an additional advantage: when present, it makes the method more broadly applicable and allows the G1 fractions of different sources to be compared directly. In such cases, the G1 fraction alone can provide a useful indication of the relative recombination timescale, without requiring repeated simulations for each detection threshold. Nevertheless, the method itself does not rely on the G1 fraction being invariant with respect to the detection threshold.

\begin{figure*}
\centering
\includegraphics[width=0.7\textwidth]{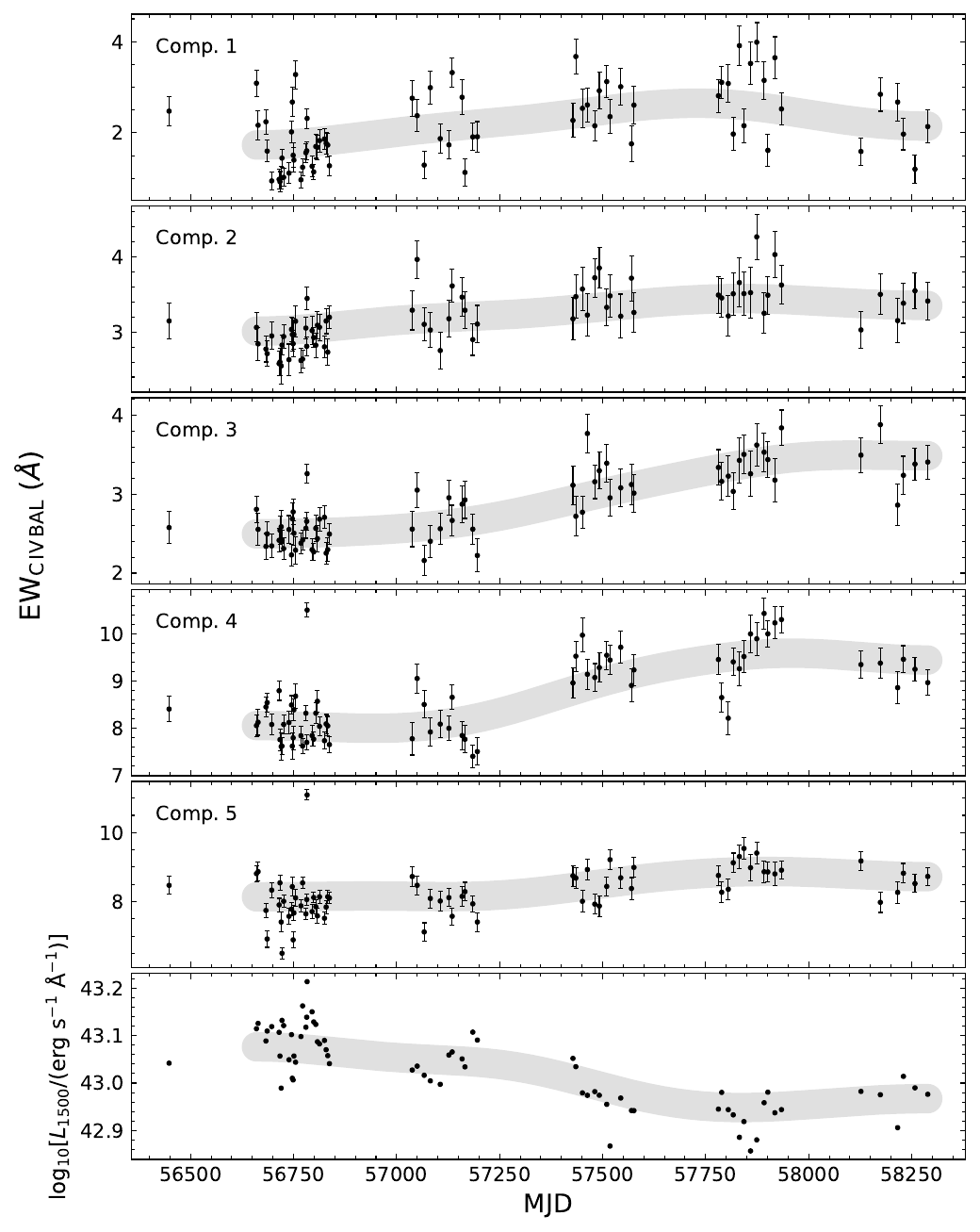}
\caption{\textbf{Temporal evolution of the equivalent widths (EWs) of the six absorption components and the continuum luminosity at 1500 \AA.} 
The thick gray curves represent the smoothed long-term trends. Over the monitoring period, the continuum luminosity exhibits a gradual decline, whereas the EWs of the outflow components generally increase, consistent with an overall anti-correlation between absorption strength and continuum luminosity. 
On shorter timescales, the anti-correlation between the equivalent widths and the continuum luminosity can also be discerned, although it is not expected to exhibit a one-to-one correspondence at every epoch because of uncertainties in the continuum fitting.}
\label{fig_ex9}
\end{figure*}

\begin{figure*}
\centering
\includegraphics[width=0.9\textwidth]{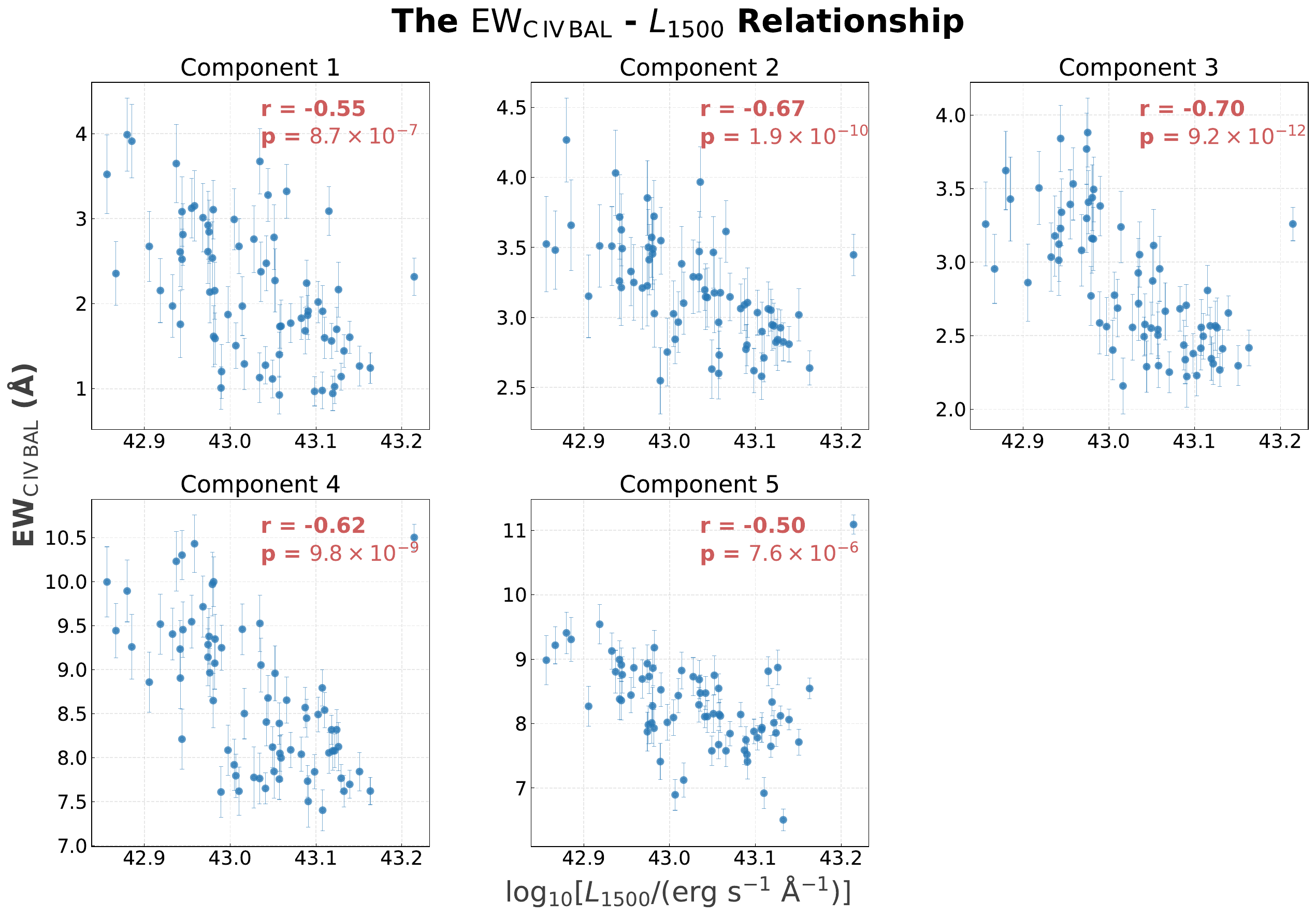}
\caption{\textbf{Correlation between C IV equivalent width and UV luminosity at 1500\AA.}
A scatter plot of the equivalent width (EW) of different velocity components of the C IV broad absorption line outflow as a function of the luminosity at 1500\AA. The values of \( r \) and \( p \) represent the Spearman rank correlation coefficient and its significance level, respectively. A significant correlation is observed, indicating that the variability of the broad absorption line is primarily driven by fluctuations in the incident ionizing continuum.}\label{fig_ex2}
\end{figure*}

\begin{figure*}
    \centering
    \includegraphics[width=0.9\textwidth]{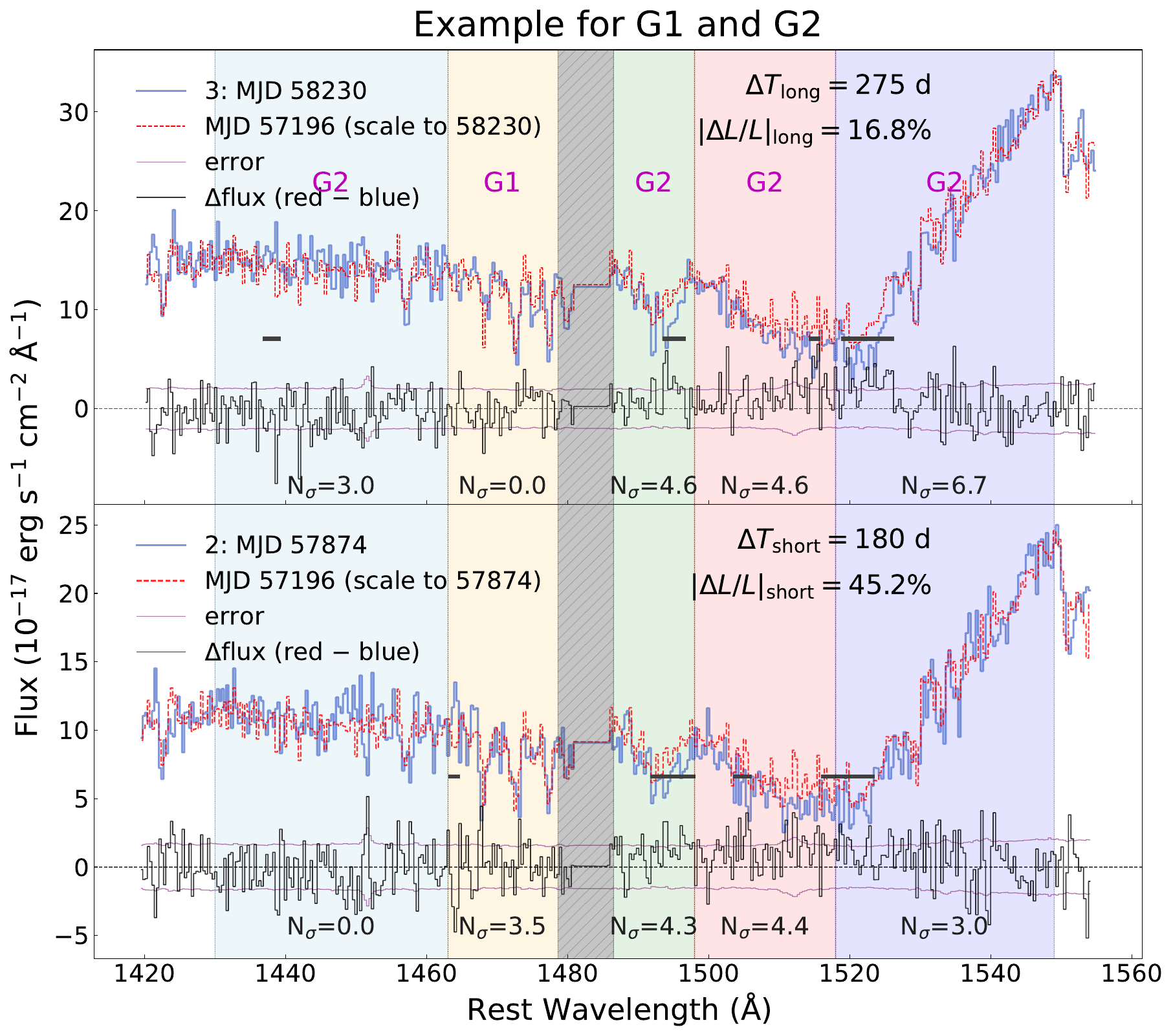}
    \caption{\textbf{Examples of broad absorption line variability event identification.}
    An example of variability event identification. In each panel, the background color blocks correspond to different velocity components, consistent with previous figures, while the black hatched regions indicate masked spectral anomaly areas. 
    The red and blue lines represent spectra from two different epochs, with the time interval between observations labeled at the top of each panel. The red line has been scaled using a double power-law function and supplemented with Gaussian components for the emission lines to match the blue spectrum. 
     Black markers below the spectra indicate the identified variability intervals, with the \( N_{\sigma} \) values calculated and displayed for each velocity component. According to the classification criteria described in Section \ref{G1/G2}, the G1/G2 property of each interval is determined based on a comparison of the \( N_{\sigma} \) values measured over short and long time separations, and the resulting classification is labeled in bold pink font at the center of each interval in the upper panel.} \label{fig_ex3}
\end{figure*}

\begin{figure*}
    \centering
    \includegraphics[width=0.9\linewidth]{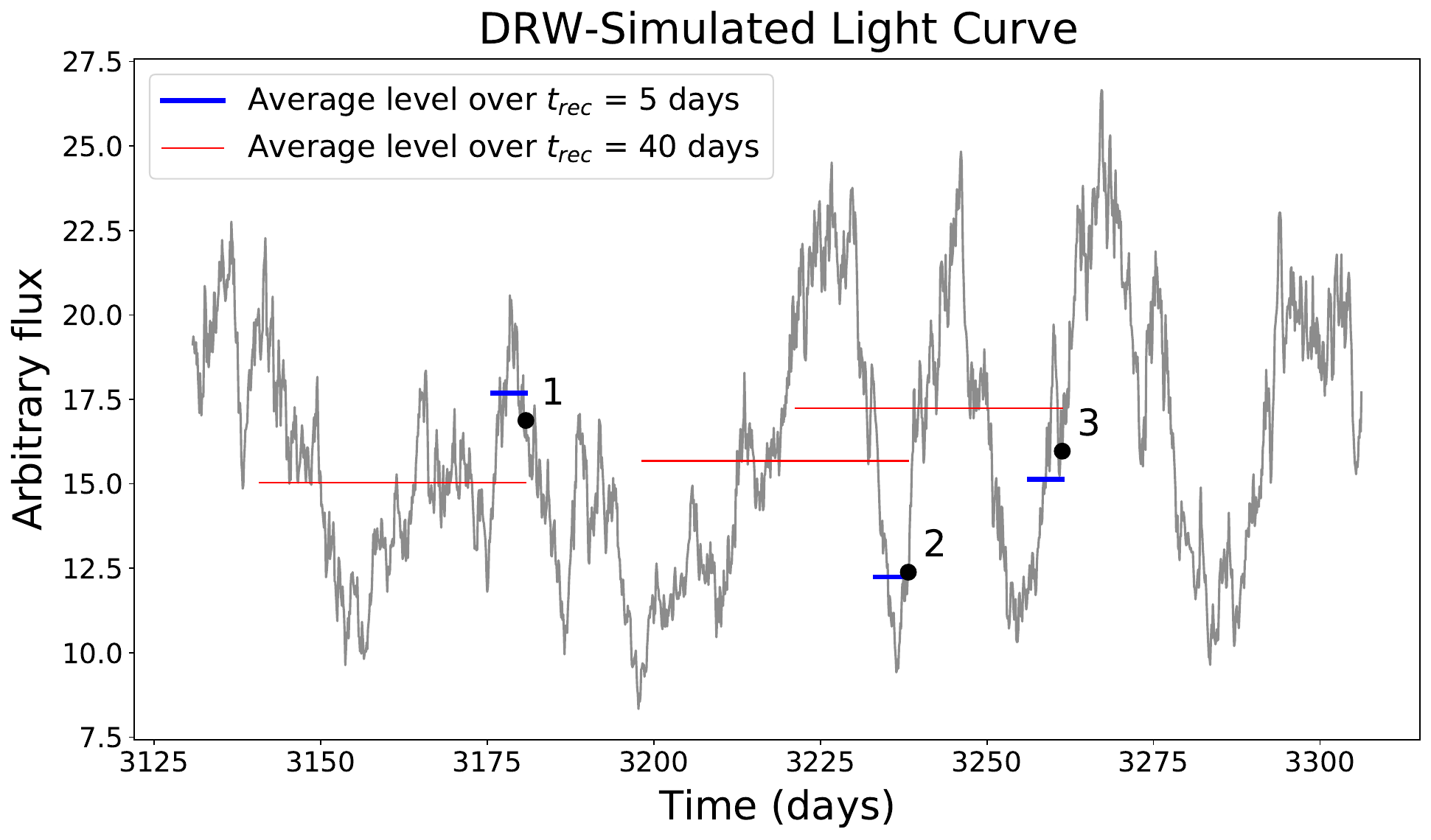}
    \caption{\textbf{Gas response to ionizing continuum variability, modeled using DRW-generated light curves. }
    The grey curve shows one realization of the DRW-generated light curve. The three numbered points mark the epochs of an observed spectral triplet, with time separations of $\Delta T_{12} = 57.4$ days and $\Delta T_{13} = 80.5$ days, corresponding to short and long intervals, respectively. The horizontal lines represent the mean flux level of the continuum over the response window defined by the gas recombination timescale $t_r$. For $t_r = 5$ days (blue lines), the mean flux level between epochs 1 and 2 differs more significantly than between epochs 1 and 3, i.e., $|\Delta L_{12}^{\rm mean}| > |\Delta L_{13}^{\rm mean}|$. Given that the mean fluxes at the three epochs are similar, this implies $|\Delta L^{\rm mean}/L|_{12}^{\rm mean} > |\Delta L^{\rm mean}/L|_{13}^{\rm mean}$, which we classify as “G1”. In contrast, for a longer recombination timescale of $t_r = 40$ days (red lines), the mean flux level variation between epochs 1 and 3 becomes larger, i.e., $|\Delta L_{13}^{\rm mean}| > |\Delta L_{12}^{\rm mean}|$, leading to $|\Delta L^{\rm mean}/L|_{13}^{\rm mean} > |\Delta L^{\rm mean}/L|_{12}^{\rm mean}$ and classification as “G2”.
    }\label{fig_ex4}
\end{figure*}

\begin{figure*}
\centering
\includegraphics[width=0.9\textwidth]{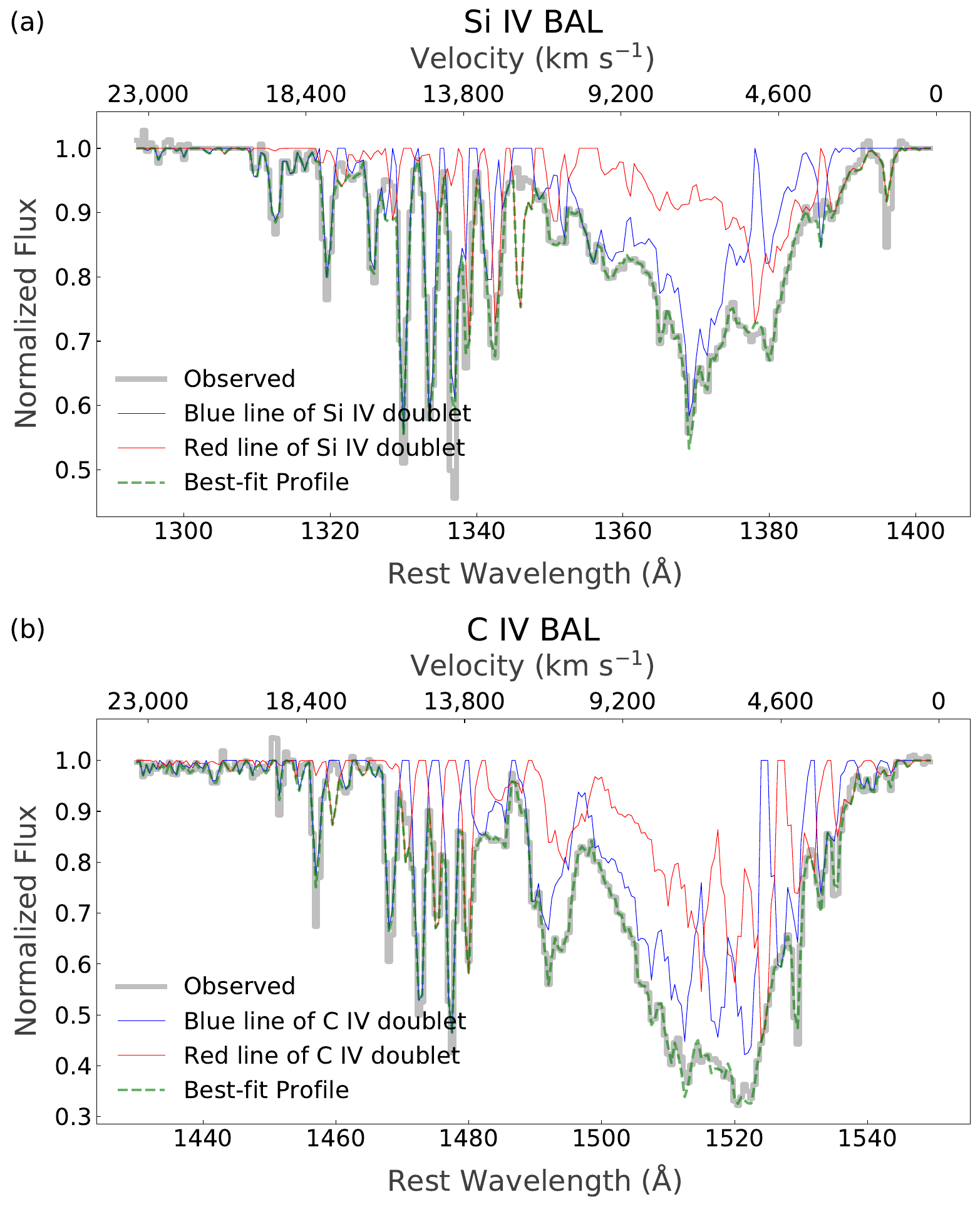}
\caption{\textbf{Partial covering absorption model fitting for C IV and Si IV absorption troughs.}
A partial covering absorption model is used to fit the Si IV and C IV absorption troughs of J1424. The gray line represents the normalized flux, while the blue and red solid lines denote the best fitted red/blue component of the doublets, respectively. The green dashed line shows the total fitted profile.}\label{fig_ex5}
\end{figure*}

\begin{figure*}
\centering
\includegraphics[width=0.75\textwidth]{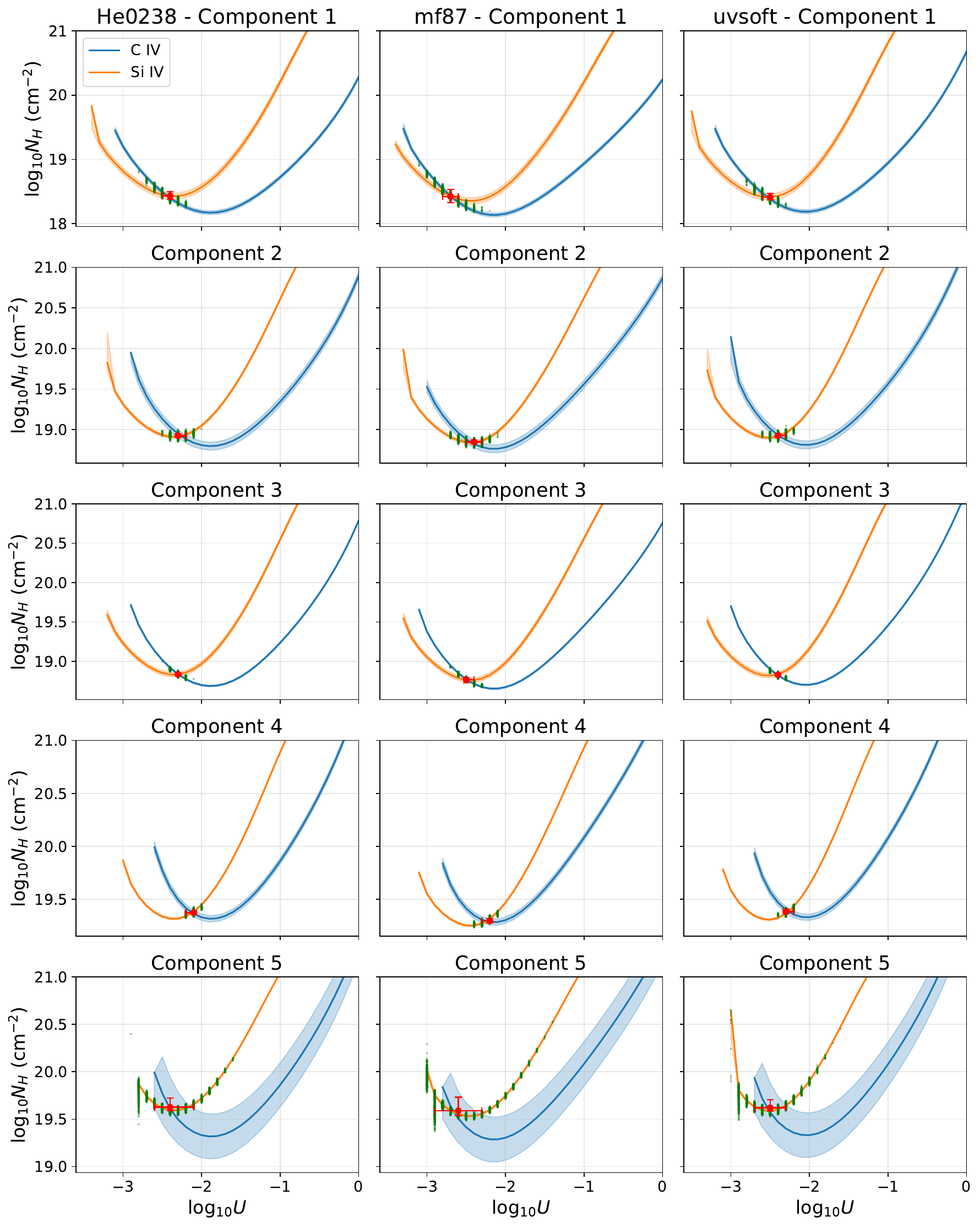}
\caption{\textbf{Ionization parameter and hydrogen column density for different velocity components.}
The ionization parameter \( U \) and hydrogen column density $N_H$ are derived from photoionization simulations using Cloudy for velocity components 1 to 5. The blue and orange curves in each panel represent the values of $N_H$ that reproduce the observed column densities of C IV and Si IV, respectively, at each value of U in the Cloudy 2D simulation grid. Shaded regions of the same color indicate the corresponding $1\sigma$ uncertainties from observations. The red cross marks the adopted values and their associated uncertainties, determined via a Monte Carlo (MC) method; the green background points show the distribution of MC-derived solutions. 
}
\label{fig_ex6}
\end{figure*}


\begin{figure*}
\centering
\includegraphics[width=0.9\textwidth]{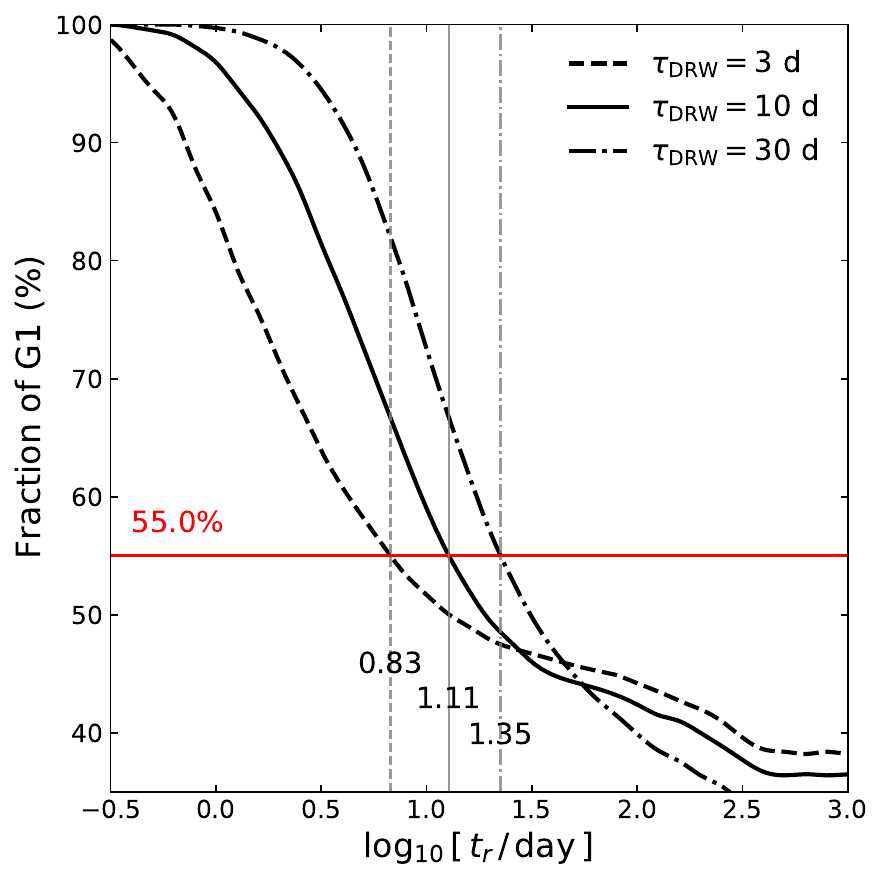}
\caption{\textbf{Effect of the Choice of Characteristic Timescale $\tau_{\mathrm{DRW}}$ in DRW-Simulated Light Curves.}
The figure illustrates the results of DRW simulations performed using characteristic timescales of 3 days and 30 days, in addition to the baseline value of $\tau_{\mathrm{DRW}} = 10$ d. The black curve shows the mapping between the G1 event probability and the recombination timescale $t_r$ for $\tau_{\mathrm{DRW}} = 10$ d, while the dashed and dotted curves correspond to the results for $\tau_{\mathrm{DRW}} = 3$ d and $30$ d, respectively. The red horizontal line marks the observed G1 event probability of 55\% for \textbf{component} 4, and the vertical grey lines indicate the corresponding values of $t_r$ on each of the three curves: \textbf{$10^{0.83}$ d, $10^{1.11}$ d, and $10^{1.35}$ d}. As $\tau_{\mathrm{DRW}}$ increases from 3 to 30 days (a one-order-of-magnitude change), the resulting $t_r$ increases by approximately a factor of 3, while the corresponding outflow distance $R \propto t_r^{1/2}$ increases by only $\sim 1.82$ times. Moreover, the simulated mappings remain monotonically decreasing across all values of $\tau_{\mathrm{DRW}}$, and thus do not affect our overall conclusions.}
\label{fig_ex7}
\end{figure*}


\begin{figure*}
\centering
\includegraphics[width=0.9\textwidth]{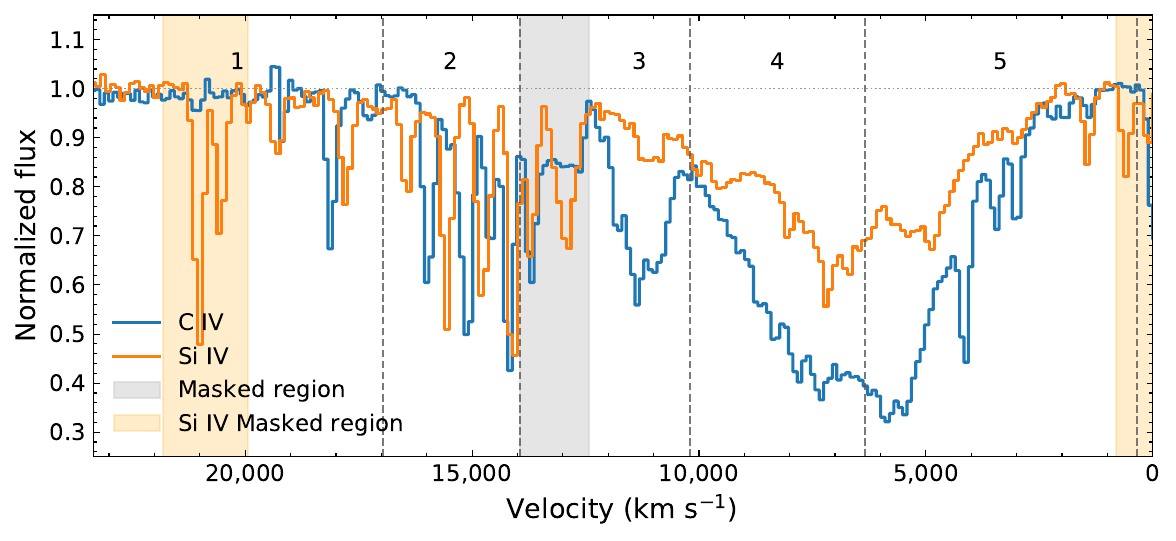}
\caption{\textbf{Velocity profiles of the C IV and Si IV absorption lines.}
The velocity conversion is performed using the red component of each doublet as the reference wavelength. Most absorption components exhibit corresponding structures over similar velocity components in both the C IV and Si IV profiles, supporting a common intrinsic origin. Small offsets in several narrow spikes may arise from multiple unresolved sub-outflows with different relative C IV and Si IV absorption strengths, leading to slight shifts in the observed local trough minima. By contrast, intervening absorbers are typically isolated and randomly distributed doublets, making such systematic correspondence less likely to occur by chance. Two Si IV doublet features at the highest-velocity end and around the zero-velocity boundary lack corresponding C IV absorption components and are therefore likely associated with intervening absorbers; these features are excluded from the subsequent ionic column-density fitting.}
\label{fig_ex8}
\end{figure*}

\begin{figure*}
\centering
\includegraphics[width=0.9\textwidth]{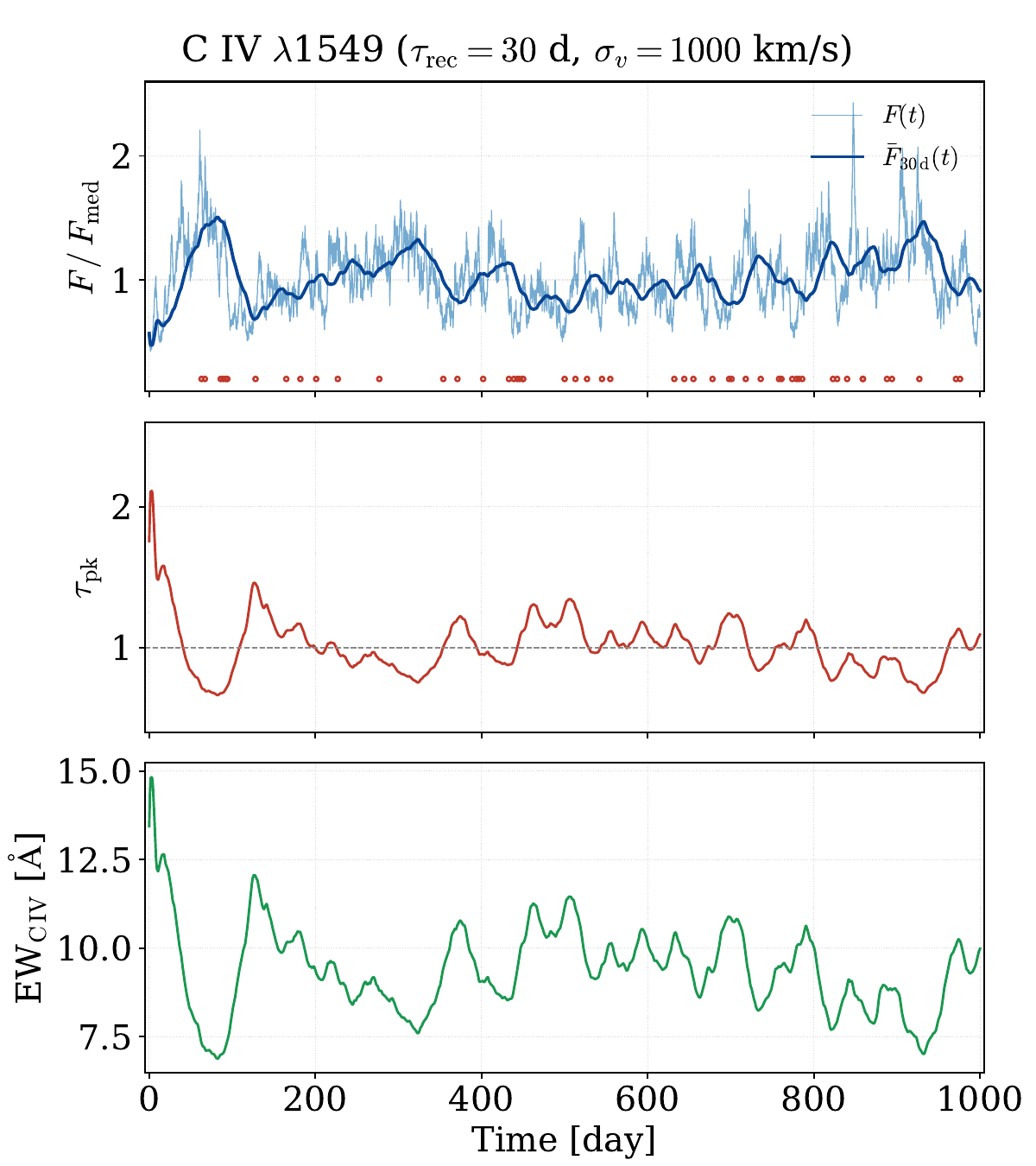}
\caption{\textbf{Negative-response C\,IV $\lambda1549$ absorption simulation on a 1000-day DRW continuum light curve}, assuming a Gaussian optical-depth profile ($\sigma_v=1000$ km\,s$^{-1}$), a recombination timescale $\tau_{\rm rec}=30$ d, and an optical-depth response slope of $-1$. \emph{(Top)} Instantaneous continuum $F(t)$ and the 30-day running mean $\bar F(t)$ that drives the response; open red circles mark the 50 sampled observational epochs. \emph{(Middle)} Peak optical depth $\tau_{\rm pk}(t)=\tau_{\rm ref}\,\bar F_{\rm med}/\bar F(t)$ (dashed line: $\tau_{\rm ref}=1$). \emph{(Bottom)} Predicted equivalent width ${\rm EW}(t)$.}
\label{fig_ex10}
\end{figure*}

\begin{figure*}
\centering
\includegraphics[width=0.9\textwidth]{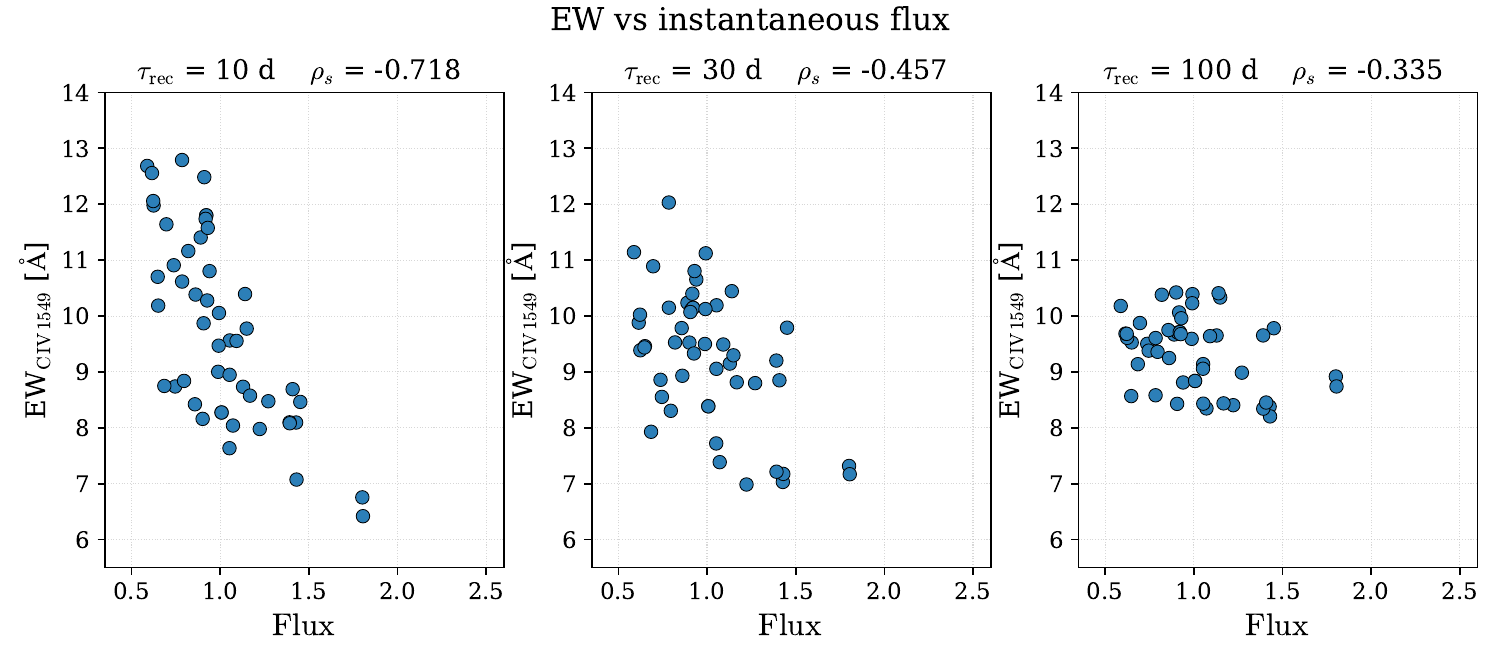}
\caption{\textbf{Predicted EW versus instantaneous continuum flux at the 50 sampled epochs}, for recombination timescales $\tau_{\rm rec}=10$ d (\emph{left}), 30 d (\emph{middle}), and 100 d (\emph{right}). The negative EW--continuum correlation weakens monotonically with $\tau_{\rm rec}$: Spearman coefficients $\rho_s=-0.72$ ($p=4\times10^{-9}$), $-0.46$ ($p=9\times10^{-4}$), and $-0.34$ ($p=2\times10^{-2}$), respectively. Vertical dashed lines mark $F_{\rm ref}$.}

\label{fig_ex11}
\end{figure*}

\begin{figure*}
\centering
\includegraphics[width=0.9\textwidth]{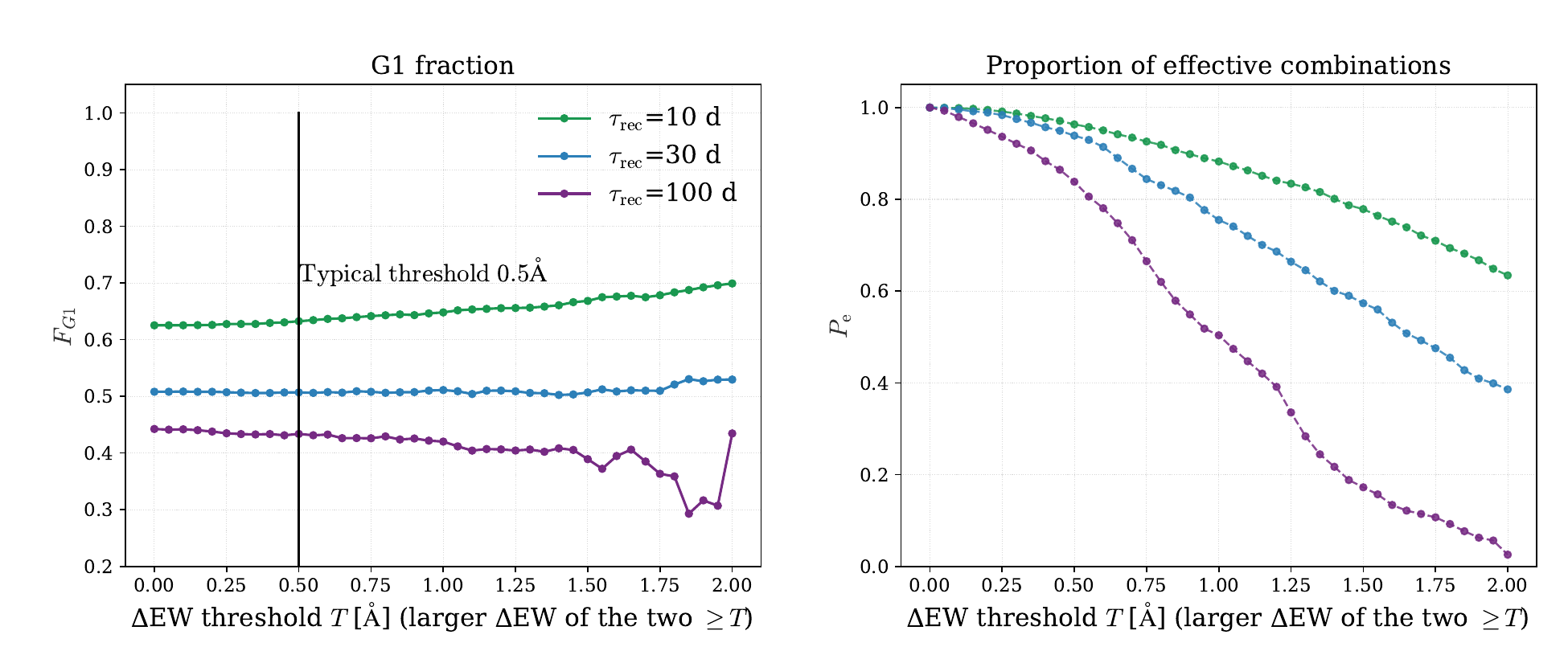}
\caption{\textbf{Sensitivity of the G1 fraction to the EW detection threshold $T$} (22,717 examples selected with RATIO$=1.2$; the short-interval pair shows a $>20\%$ larger fractional continuum variation). \emph{Left} G1/(G1+G2) versus $T$ for $\tau_{\rm rec}=10$ d (green), 30 d (blue), and 100 d (purple); the dotted line marks 0.5. \emph{Right} fraction of examples retained at each $T$, \textbf{i.e.,}\ satisfying $\max(\Delta{\rm EW}_S,\Delta{\rm EW}_L)\ge T$. Over the adopted detection regime $T=0$--$0.5$\,\AA (corresponding to a 5\,\AA trough width and a typical depth variation of 0.1), the G1 fraction shifts by less than $0.01$ for all three timescales, while at least $\sim$84\% of the examples remain detectable. Appreciable changes emerge only at large $T$ with long $\tau_{\rm rec}$, where the retained sample collapses (\textbf{e.g.,} \ $\sim$3\% at $T=2$\,\AA\ and $\tau_{\rm rec}=100$ d).}

\label{fig_ex12}
\end{figure*}

\addtocounter{table}{0}
\begin{table}
\centering
\begin{threeparttable}  
\caption{Physical parameters of BAL components in J1424}
\label{tab:bal_params}
\small
\begin{tabular}{ccccccc}
\hline
Component & \begin{tabular}[c]{@{}c@{}}$v$\\ (km s$^{-1}$)\end{tabular}  & \begin{tabular}[c]{@{}c@{}}$\log_{10} t_r$\\(days)\end{tabular} & \begin{tabular}[c]{@{}c@{}}$\log_{10} n_e$\\ (cm$^{-3}$)\end{tabular} & \begin{tabular}[c]{@{}c@{}}$\log_{10} N_\mathrm{H}$\\ (cm$^{-2}$)\end{tabular} & $\log_{10} U$ & \begin{tabular}[c]{@{}c@{}}$\log_{10} R$\\ (pc)\end{tabular}  \\
\hline
1 & $20520$ & $1.27\pm0.05$ & $5.47 \pm 0.05$ & $18.42^{+0.05}_{-0.04}$ & $-2.53^{+0.03}_{-0.06}$ & $2.70_{-0.03}^{+0.03}$  \\
2 & $15531$ & $1.25\pm0.06$ & $5.51 \pm 0.06$ & $18.90^{+0.01}_{-0.01}$ & $-2.37^{+0.06}_{-0.03}$ & $2.59_{-0.04}^{+0.04}$  \\
3 & $11198$ & $2.16\pm0.15$ & $4.60 \pm 0.15$ & $18.81^{+0.01}_{-0.02}$ & $-2.40^{+0.03}_{-0.00}$ & $3.06_{-0.09}^{+0.07}$  \\
4 & $8057$  & $1.11\pm0.03$ & $5.66 \pm 0.03$ & $19.35^{+0.01}_{-0.01}$ & $-2.20^{+0.03}_{-0.05}$ & $2.44_{-0.02}^{+0.02}$  \\
5 & $3041$  & $1.93\pm0.18$ & $4.82 \pm 0.18$ & $19.61^{+0.07}_{-0.03}$ & $-2.50^{+0.16}_{-0.14}$ & $3.03_{-0.12}^{+0.11}$ \\
\hline
\end{tabular}
\begin{tablenotes}
\item \textbf{Notes:} The velocity values represent the central velocity of each BAL component. $t_r$ is the recombination timescale, $n_e$ is the electron density, $N_\mathrm{H}$ is the hydrogen column density, $U$ is the ionization parameter, $R$ is the distance from the central source. 
\end{tablenotes}
\end{threeparttable}
\end{table}

\begin{landscape}
\begin{table}[htbp]
\renewcommand{\tablename}{Supplementary Table}
\centering
\caption[]{\textbf{Examples of identified BAL variability events of component 1 (partial)}. A total of $1679$ variability events are identified for component 1. Out of these, $844$ events are classified as G1, yielding a G1 fraction of $50.3 \pm 1.2\% \left( 844/1679 \right)$. The subscripts "short" and "long" represent the short and long observation intervals, respectively. }
\begin{tabular}{cccccccc}
\hline
No. & $\Delta T_{\rm short}$ & $|\Delta L/L|_{\rm short}$ & $N_{\sigma,short}$ & $\Delta T_{\rm long}$ & $|\Delta L/L|_{\rm long}$ & $N_{\sigma,long}$ & Type of Component 1 \\
\hline
1 & 57.4 & 0.302 & 3.69 & 71.5 & 0.081 & 0.00 & G1 \\
2 & 57.4 & 0.302 & 3.69 & 182.6 & 0.051 & 3.17 & G1 \\
3 & 125.2 & 0.252 & 3.68 & 182.6 & 0.051 & 3.17 & G1 \\
4 & 57.4 & 0.302 & 3.69 & 190.8 & 0.077 & 0.00 & G1 \\
5 & 57.4 & 0.302 & 3.69 & 356.4 & 0.064 & 0.00 & G1 \\
\dots & \dots & \dots & \dots & \dots & \dots & \dots & \dots \\
1679 & 271.1 & 0.438 & 0.00 & 274.8 & 0.168 & 3.05 & G2 \\
\hline
\multicolumn{2}{l}{Component 1} Fraction of G1 (\%) :& & & & & & 50.3 $\pm$ 1.2\\
\hline
\end{tabular}
\end{table}
\end{landscape}

\begin{landscape}
\begin{table}[htbp]
\renewcommand{\tablename}{Supplementary Table}
\centering
\caption[]{\textbf{Examples of identified BAL variability events of component 2 (partial)}. A total of $976$ variability events are recorded for component 2. Of these, $496$ events are classified as G1, yielding a G1 fraction of $50.8 \pm 1.6\% \left( 496/976 \right)$. The subscripts "short" and "long" represent the short and long observation intervals, respectively. }
\begin{tabular}{cccccccc}
\hline
No. & $\Delta T_{\rm short}$ & $|\Delta L/L|_{\rm short}$ & $N_{\sigma,short}$ & $\Delta T_{\rm long}$ & $|\Delta L/L|_{\rm long}$ & $N_{\sigma,long}$ & Type of Component 2 \\
\hline
1 & 125.2 & 0.252 & 3.07 & 182.6 & 0.051 & 0.00 & G1 \\
2 & 296.8 & 0.456 & 0.00 & 354.2 & 0.160 & 3.34 & G2 \\
3 & 310.4 & 0.579 & 3.29 & 367.8 & 0.289 & 0.00 & G1 \\
4 & 317.6 & 0.615 & 3.90 & 375.0 & 0.328 & 0.00 & G1 \\
5 & 321.6 & 0.608 & 3.52 & 379.0 & 0.321 & 0.00 & G1 \\
\dots & \dots & \dots & \dots & \dots & \dots & \dots & \dots \\
976 & 367.5 & 0.383 & 0.00 & 378.7 & 0.160 & 3.01 & G2 \\
\hline
\multicolumn{2}{l}{Component 2} Fraction of G1 (\%) :& & & & & & 50.8 $\pm$ 1.6\\
\hline
\end{tabular}
\end{table}
\end{landscape}

\begin{landscape}
\begin{table}[htbp]
\renewcommand{\tablename}{Supplementary Table}
\centering
\caption[]{\textbf{Examples of identified BAL variability events of component 3 (partial)}. A total of $1735$ variability events are recorded for component 3. Of these, $715$ events are classified as G1, yielding a G1 fraction of $41.2 \pm 1.2\% \left( 715/1735 \right)$. The subscripts "short" and "long" represent the short and long observation intervals, respectively. }
\begin{tabular}{cccccccc}
\hline
No. & $\Delta T_{\rm short}$ & $|\Delta L/L|_{\rm short}$ & $N_{\sigma,short}$ & $\Delta T_{\rm long}$ & $|\Delta L/L|_{\rm long}$ & $N_{\sigma,long}$ & Type of Component 3 \\
\hline
1 & 296.8 & 0.456 & 3.58 & 354.2 & 0.160 & 0.00 & G1 \\
2 & 317.6 & 0.615 & 3.56 & 375.0 & 0.328 & 0.00 & G1 \\
3 & 321.6 & 0.608 & 3.53 & 379.0 & 0.321 & 0.00 & G1 \\
4 & 388.8 & 0.402 & 3.35 & 446.2 & 0.103 & 0.00 & G1 \\
5 & 401.3 & 0.428 & 3.71 & 458.7 & 0.130 & 4.77 & G2 \\
\dots & \dots & \dots & \dots & \dots & \dots & \dots & \dots \\
1735 & 271.1 & 0.438 & 4.14 & 282.2 & 0.216 & 4.26 & G2 \\
\hline
\multicolumn{2}{l}{Component 3} Fraction of G1 (\%) :& & & & & & 41.2 $\pm$ 1.2\\
\hline
\end{tabular}
\end{table}
\end{landscape}

\begin{landscape}
\begin{table}[htbp]
\renewcommand{\tablename}{Supplementary Table}
\centering
\caption[]{\textbf{Examples of identified BAL variability events of component 4 (partial)}. A total of $2846$ variability events are identified for component 4. Out of these, $1564$ are classified as G1, yielding a G1 fraction of $55.0 \pm 0.9\% \left( 1564/2846 \right)$. The subscripts "short" and "long" represent the short and long observation intervals, respectively. }
\begin{tabular}{cccccccc}
\hline
No. & $\Delta T_{\rm short}$ & $|\Delta L/L|_{\rm short}$ & $N_{\sigma,short}$ & $\Delta T_{\rm long}$ & $|\Delta L/L|_{\rm long}$ & $N_{\sigma,long}$ & Type of Component 4 \\
\hline
1 & 296.8 & 0.456 & 0.00 & 354.2 & 0.160 & 3.35 & G2 \\
2 & 57.4 & 0.302 & 0.00 & 356.4 & 0.064 & 3.53 & G2 \\
3 & 299.0 & 0.365 & 0.00 & 356.4 & 0.064 & 3.53 & G2 \\
4 & 303.2 & 0.401 & 3.56 & 360.6 & 0.102 & 0.00 & G1 \\
5 & 317.6 & 0.615 & 3.38 & 375.0 & 0.328 & 2.18 & G1 \\
\dots & \dots & \dots & \dots & \dots & \dots & \dots & \dots \\
2846 & 271.1 & 0.438 & 3.44 & 282.2 & 0.216 & 3.19 & G1 \\
\hline
\multicolumn{2}{l}{Component 4} Fraction of G1 (\%) :& & & & & & 55.0 $\pm$ 0.9\\
\hline
\end{tabular}
\end{table}
\end{landscape}

\begin{landscape}
\begin{table}[htbp]
\renewcommand{\tablename}{Supplementary Table}
\centering
\caption[]{\textbf{Examples of identified BAL variability events of component 5 (partial)}. A total of $1435$ variability events are identified for component 5. Out of these, $616$ are classified as G1, yielding a G1 fraction of $42.9 \pm 1.3\% \left( 616/1435 \right)$. The subscripts "short" and "long" represent the short and long observation intervals, respectively. }
\begin{tabular}{cccccccc}
\hline
No. & $\Delta T_{\rm short}$ & $|\Delta L/L|_{\rm short}$ & $N_{\sigma,short}$ & $\Delta T_{\rm long}$ & $|\Delta L/L|_{\rm long}$ & $N_{\sigma,long}$ & Type of Component 5 \\
\hline
1 & 57.4 & 0.302 & 0.00 & 356.4 & 0.064 & 3.18 & G2 \\
2 & 299.0 & 0.365 & 0.00 & 356.4 & 0.064 & 3.18 & G2 \\
3 & 303.2 & 0.401 & 3.16 & 360.6 & 0.102 & 3.21 & G2 \\
4 & 209.1 & 0.405 & 3.41 & 266.5 & 0.106 & 0.00 & G1 \\
5 & 326.3 & 0.459 & 0.00 & 383.7 & 0.163 & 3.12 & G2 \\
\dots & \dots & \dots & \dots & \dots & \dots & \dots & \dots \\
1435 & 271.1 & 0.438 & 4.81 & 282.2 & 0.216 & 0.00 & G1 \\
\hline
\multicolumn{2}{l}{Component 5} Fraction of G1 (\%) :& & & & & & 42.9 $\pm$ 1.3\\
\hline
\end{tabular}
\end{table}
\end{landscape}

\bibliographystyle{scibull_custom}
\bibliography{ref}

\clearpage